\documentclass[12pt]{article}

\usepackage[T1]{fontenc}
\usepackage[utf8]{inputenc}
\usepackage{newpxtext}
\usepackage[margin=1.0in]{geometry}
\usepackage{microtype}
\usepackage{setspace}
\usepackage{amsmath,amssymb,amsthm,mathtools}
\usepackage{newpxmath}
\usepackage{booktabs}
\usepackage{array}
\usepackage{multirow}
\newcommand{\se}[1]{{\footnotesize\color{darkgray}(#1)}}
\usepackage{pdflscape}
\usepackage{longtable}
\usepackage{graphicx}
\usepackage{tikz}

\usepackage[round,authoryear]{natbib}
\setcitestyle{aysep={},citesep={,}}

\newcommand{\citealiases}{\defcitealias{LMS2022}{LMS (2022)}}
\citealiases

\usepackage{bibunits}
\makeatletter
\def\@bibunitname{\jobname.\the\@bibunitauxcnt}
\newcommand{\appendixcitekeys}{%
  \def\@extra@b@citeb{@app}\def\@extra@binfo{@app}\citealiases}
\makeatother

\usepackage{xcolor}
\definecolor{linknavy}{HTML}{216869}
\usepackage{hyperref}

\newcommand{\papertitle}{Dividing the Rents}
\newcommand{\authorBhuller}{Manudeep Bhuller}
\newcommand{\authorHermo}{Santiago Hermo}

\hypersetup{
    colorlinks=true,
    allcolors=linknavy,
    pdftitle={\papertitle},
    pdfauthor={\authorBhuller, \authorHermo}
}

\newcommand{\StayersWithinJobEarly}{414,158}
\newcommand{\StayersWithinJobMiddle}{428,646}
\newcommand{\StayersWithinJobLate}{446,485}

\newcommand{\FirmsWithinJobEarly}{54,422}
\newcommand{\FirmsWithinJobMiddle}{55,711}
\newcommand{\FirmsWithinJobLate}{61,602}

\newcommand{\ElastLWSalesPerWorkerEarly}{-4.48}

\newcommand{\ElastLWTotalSalesEarly}{9.46}

\newcommand{\RhoVSalesPerWorkerEarly}{0.0618}

\newcommand{\RhoVTotalSalesEarly}{0.2316}

\newcommand{\RhoVSalesPerWorkerEarlyFourDecimals}{0.0618}
\newcommand{\RhoVTotalSalesEarlyFourDecimals}{0.2316}

\newcommand{\RhoVRatioEarly}{3.7}

\newcommand{\RhoVCCHKEarly}{0.056}

\newcommand{\OmegaEarly}{0.498}

\newcommand{\GammaSEarly}{0.56}

\newcommand{\RhoVResEmpEarly}{-0.1066}

\newcommand{\ResidualVarianceShareEarly}{65}

\newcommand{\DivisionBiasPercentEarly}{73}

\newcommand{\DivisionBiasPercentLate}{88}

\newcommand{\ElastLWBhullerPortugal}{5.41}

\newcommand{\ElastLWGarinSilverio}{3.25}

\newcommand{\ElastLWMedian}{3.38}

\newcommand{\MedianRhoVNorm}{0.042}
\newcommand{\MedianRhoVNotNorm}{0.289}
\newcommand{\MedianRhoVRatio}{6.9}
\newcommand{\MedianRhoVVAOnlyNorm}{0.067}
\newcommand{\MedianRhoVVAOnlyNotNorm}{0.414}

\newcommand{\RhoVPWBastos}{0.3269}
\newcommand{\RhoVPWBhullerPortugal}{0.2092}
\newcommand{\RhoVPWGarinSilverio}{0.3509}

\newtheorem{proposition}{Proposition}

\DeclareMathOperator{\E}{\mathrm{E}}
\DeclareMathOperator{\Cov}{\mathrm{Cov}}
\DeclareMathOperator{\Var}{\mathrm{Var}}

\title{\Huge\papertitle%
       \thanks{
        \textit{Acknowledgments}:
        Manudeep Bhuller received funding from the European Union's Horizon Europe 
        Research and Innovation Programme under Grant Agreement No. 101043127. 
        We are grateful to Peter Hull, Patrick Kline, Samuel Škoda, Jan Stuhler, and 
        Mitchell Watt for helpful comments.
        All errors are our own.}}
\author{\authorBhuller%
          \thanks{University of Oslo, Statistics Norway, CEPR, IZA, and CESifo.
                  E-mail: \href{mailto:manudeep.bhuller@econ.uio.no}{manudeep.bhuller@econ.uio.no}}
        \and
        \authorHermo%
          \thanks{Monash University and RFBerlin.
                  E-mail: \href{mailto:santiago.hermo@monash.edu}{santiago.hermo@monash.edu}}}
\date{\today}

\begin{document}

\maketitle

\begin{abstract}
  \doublespacing
  Rent-sharing elasticities are widely used as measures of labor market 
  imperfections.
  A common reading of the literature suggests that wages respond to productivity
  with a rent-sharing elasticity of around 0.1.
  We revisit this literature, finding that elasticities are reported 
  inconsistently across studies involving different target parameters and
  shock normalizations, and show that these choices matter substantively.
  The normalization of demand shocks by firm size, as is often done in this 
  literature, introduces a division bias that severely attenuates conventional 
  estimates.
  Our findings suggest that the rent-sharing elasticities are two to five times 
  the current consensus value.
\end{abstract}

\vfill

\thispagestyle{empty}
\clearpage
\setcounter{page}{1}

\begin{bibunit}

\section{Introduction}
\label{sec:introduction}

The pass-through of productivity to wages, typically referred to as the 
rent-sharing elasticity, is a widely reported parameter in labor economics.
Seminal studies use it to quantify the share of rents captured by unions 
\citep[e.g.,][]{AbowdLemieux1993} or the allocation of risk between firms and 
workers \citep[e.g.,][]{GuisoPistaferriSchivardi2005}.
More recently, rent-sharing elasticities have been used to infer firm-level 
labor supply elasticities \citep[e.g.,][]{LMS2022}, 
to discipline structural models of labor market power \citep[e.g.,][]{BHM2022}, 
and to study the incidence of demand shocks \citep[e.g.,][]{kline2019patents}.
A common reading of the literature is that wages respond to productivity with an
elasticity of around 0.1, with a consensus range of 0.05 to 0.15 
\citep[e.g.,][]{CCHK2018,JagerEtAl2020,Manning2021}. 
These low estimates are puzzling, as the standard isoelastic monopsony model 
implies that the elasticity should be exactly one 
(see discussions in \citealp{Manning2021} and \citealp{Kline2025}).%
\footnote{This consensus also informs policy discussions about the role of 
  labor market competition, worker mobility, and wage-setting institutions 
  in shaping wage inequality \citep[see, e.g.,][]{Criscuolo2021}.}

The wage pass-through, however, refers to different target parameters.
Partly influenced by early work on bargaining over quasi-rents per worker
\citep[e.g.,][]{McDonaldSolow1981,BrownAshenfelter1986}, many studies report the 
elasticity of wages with respect to value added per worker $V$, 
$\rho_V$ \citep[e.g.,][]{CCHK2018,kline2019patents,MertensEtAl2026}.
Other recent studies focus instead on the elasticity of wages with respect to total value 
added $Y$, 
$\rho_Y$ \citep[e.g.,][]{LMS2022,GarinSilverio2024,BhullerEtAl2026}.
Similarly, some studies normalize firm-level demand shocks by the firm's 
employment size, whereas others do not.
There is little guidance on how to interpret these different estimands and the
effects of normalizing the shocks by employment.

This paper derives novel results that clarify the interpretation of the two 
rent-sharing elasticities and illustrate the perils of normalizing demand shocks 
by firm employment.
First, we show that the difference between the inverses of the two rent-sharing
elasticities is identically equal to the employment-to-wage elasticity $\varepsilon_{LW}$, that is, 
$1/\rho_Y - 1/\rho_V = \varepsilon_{LW}$.
Theoretical frameworks in which employment responds positively to an 
increase in labor demand imply $\varepsilon_{LW}>0$, and thus we expect 
to find $\rho_Y<\rho_V$ in studies using demand shocks for identification.

Next, we show the implications of normalizing demand shock instruments by firm 
size for the measurement of per-worker rent-sharing elasticities.
Instruments that are normalized by size, such as sales per worker in 
\cite{CCHK2018} or patent value per worker in \cite{BellBukowskiMachin2024}, 
capture variation both in the ``total'' instrument, i.e., sales or patent value,
and in the normalizing scale, i.e., size, that is orthogonal to the shock.
While a positive demand shock increases both wages and value added per worker, 
the residual variation in the normalizing scale is expected to reduce value 
added per worker and increase wages.
In particular, residual employment growth reduces value added per worker 
whenever the associated increase in total value added is less than proportional.
Meanwhile, the increasing wage is expected under $\varepsilon_{LW}>0$, as the 
firm must raise wages to attract workers.
As a result, a size-normalized instrument introduces a division bias attenuating 
the estimated per-worker elasticity $\rho_V$.

In settings where the available demand shock instrument may be contaminated 
by correlated labor supply shifts, the researcher might opt for normalizing 
the instrument by firm size to limit the influence of this 
confounding variation.
We show that such size-normalizations are valid only under special circumstances. 
In other cases, size-normalizations need not remove the contamination bias. 
Thus, in practice, both instruments that are scaled by size and those that are not 
may turn out to be invalid.

Based on these insights, we revisit the rent-sharing literature.
We start by classifying existing studies according to whether they use a 
size-normalized shock instrument or not. 
We focus on per-worker measures of firm profitability, such as value added, 
quasi-rents, or profits per worker.
We use reported elasticities when available and otherwise compute them from the 
study's reported estimates.
The median per-worker rent-sharing elasticity is \MedianRhoVNorm\ 
among studies that divide the instrument by the firm's own employment.
By contrast, among studies that do not divide the demand shock instrument by
employment, the median is \MedianRhoVNotNorm, or \MedianRhoVRatio\ times as 
large.
Elasticities from the latter group are as much as two to five times the 
consensus value of 0.1 reported in the literature.
Examples include studies using innovation shocks 
\citep[e.g.,][]{VanReenen1996, kline2019patents}, 
exchange rate and trade shocks \citep[e.g.,][]{Martins2009, GarinSilverio2024}, 
procurement shocks \citep[e.g.,][]{LMS2022, KroftEtAl2025}, 
or energy cost shocks \citep[e.g.,][]{MertensEtAl2026}.

To sharpen the comparison, we use Portuguese data to estimate the per-worker 
rent-sharing elasticity $\rho_V$ using two different instruments: one that is 
size-normalized and another that is not.
We thus construct alternative estimates for the same target parameter using the exact same
dataset and empirical design, varying only the choice of instrument. 
Using a size-normalized instrument---growth in sales per worker---following the 
empirical design of \citet{CCHK2018}, we obtain an estimated elasticity of 
\RhoVSalesPerWorkerEarlyFourDecimals, while using an unscaled 
instrument---growth in total sales---we obtain an estimated elasticity of
\RhoVTotalSalesEarlyFourDecimals, which is \RhoVRatioEarly\ times as large.
We benchmark these estimates against those reported or implied by other studies 
for Portugal, finding that size-normalized instruments deliver substantially 
smaller elasticities.
For instance, the responses to export demand shocks in \citet{GarinSilverio2024} 
and \citet{BastosMonteiroStraume2026} imply elasticities 
of \RhoVPWGarinSilverio\ and \RhoVPWBastos.

Finally, we use the identity between the inverses of the two rent-sharing 
elasticities and the employment-to-wage elasticity as an organizing device for 
an updated review of the recent literature providing evidence using plausibly 
exogenous demand shocks.
We focus on recent studies that allow us to reconstruct both rent-sharing 
elasticities and the employment-to-wage elasticity.
The median employment-to-wage elasticity is \ElastLWMedian, and the positive 
estimates range between about 2 and 7, in line with a recent review 
by \citet{CaldwellDubeNaidu2026}. 
By contrast, the size-normalized instrument of \citet{CCHK2018} applied to 
Portuguese data results in a negative employment-to-wage elasticity of 
$\ElastLWSalesPerWorkerEarly$, which is inconsistent with predictions concerning 
demand shocks from standard monopsony and bargaining models.
This raises concerns about the validity and interpretation of evidence based on 
size-normalized instruments often used in the rent-sharing literature.

In recent work, \cite{Manning2021} and \cite{Kline2025} highlight a puzzle:
in the standard isoelastic monopsony model the per-worker rent-sharing 
elasticity is exactly one, whereas empirical studies tend to find elasticities 
of around 0.1, well below one.
Our findings suggest that part of this puzzle stems from a measurement 
problem embedded in shock normalizations, giving severely attenuated estimates. 
Nevertheless, while the implied per-worker rent-sharing elasticities are 
substantially larger than commonly reported, our findings do suggest that they 
remain below one, indicating that departures from the isoelastic benchmark are 
still needed to reconcile the monopsony model with the data.

The remainder of the paper is organized as follows.
Section~\ref{sec:framework} presents our theoretical framework and results.
Section~\ref{sec:evidence} reviews the literature and presents our empirical 
analysis of Portuguese data.
Section~\ref{sec:conclusion} concludes with recommendations for future research.

\section{Theory}
\label{sec:framework}

We relate per-worker and total rent-sharing elasticities through employment 
responses and characterize how size normalization affects IV estimands 
and identification.

\subsection{The Identity Between Rent-Sharing Elasticities}
\label{sec:framework_identity}

A researcher seeks to relate wages to firm-level rents.
Let $w_j$, $\ell_j$, and $y_j$ denote log mean wages, log employment, and
log value added, respectively, for firms $j\in\mathcal J$.%
\footnote{We interpret the firm mean wage as representing ``stayers'' in ongoing 
  employment relationships.}
We frame our rent measure in terms of value added, but $y_j$ could also
represent other measures, such as firm profits or quasi-rents.
By definition, log value added per worker is $v_j = y_j - \ell_j$.

We define the rent-sharing elasticities in terms of firm responses to a 
demand shock $D_j$.
For each $x\in\{w,\ell,y,v\}$, let $x_j(d)$ denote the potential outcome 
when the demand shock is $D_j=d$.
Its derivative $x_j'(d)$ gives the marginal response of outcome $x$ to the 
shock.
Averaging over firms at their realized shocks gives
\begin{equation*}
  \beta_X^* = \E[x_j'(D_j)] 
\end{equation*}
assuming the expectations exist.
The causal rent-sharing elasticities with respect to value added per worker 
and total value added are defined, respectively, as
\begin{equation*}
  \rho_V^* = \frac{\beta_W^*}{\beta_V^*}
  \qquad\text{and}\qquad
  \rho_Y^* = \frac{\beta_W^*}{\beta_Y^*} .
\end{equation*}
We view these objects as the target parameters in empirical applications.
We also define the implied employment-to-wage response ratio as
$\varepsilon_{LW}^* = \beta_L^*/\beta_W^*$. 

The researcher observes firm outcomes and an instrument $Z_j$, and 
wishes to identify the causal rent-sharing parameters.
We allow firm outcomes to have been differenced over time, as is common
practice in designs that leverage panel data.
Additionally, the outcomes and the instrument may have been residualized with 
respect to a common set of covariates.
Define the linear reduced-form coefficients as 
\begin{equation*}
  \gamma_X = \frac{\Cov(x_j, Z_j)}{\Var(Z_j)} ,
\end{equation*}
where we assume $0 < \Var(Z_j) < \infty$.
The conventional approach to estimating the rent-sharing elasticities uses 
these reduced-form coefficients to construct the IV estimands
\begin{equation*}
  \rho_V = \frac{\gamma_W}{\gamma_V}
  \qquad\text{and}\qquad
  \rho_Y = \frac{\gamma_W}{\gamma_Y} ,
\end{equation*}
which are defined whenever $\gamma_V$ and $\gamma_Y$ are nonzero.
Assuming $\gamma_W\neq 0$, the employment-to-wage response ratio is
$\varepsilon_{LW} = \gamma_L/\gamma_W$.
A causal interpretation requires assumptions on the instrument $Z_j$ that we 
discuss in the next section.
The following proposition shows that these objects are related through the 
firm-level identity $v_j = y_j - \ell_j$.

\begin{proposition}[Rent-Sharing Elasticities and the Employment Wedge]
  \label{prop:rentsharing-employment-wedge}
  \leavevmode
  \begin{enumerate}
    \setlength{\itemsep}{0pt}
    \setlength{\parskip}{0pt}
    \setlength{\parsep}{0pt}

    \item[(i)]
    Suppose $\beta_W^*$, $\beta_V^*$, and $\beta_Y^*$ are nonzero.
    The causal rent-sharing elasticities satisfy
    \begin{equation}
      \label{eq:causal-agg-rentsharing}
      \frac{1}{\rho_Y^*} - \frac{1}{\rho_V^*} = \varepsilon_{LW}^* .
    \end{equation}
    In particular, $\rho_Y^*=\rho_V^*$ if and only if $\beta_L^*=0$,
    that is, $\varepsilon_{LW}^*=0$.

    \item[(ii)]
    For any instrument $Z_j$ with nonzero $\gamma_W$, $\gamma_V$, and $\gamma_Y$, 
    the IV estimands satisfy
    \begin{equation}
      \label{eq:agg-rentsharing}
      \frac{1}{\rho_Y} - \frac{1}{\rho_V} = \varepsilon_{LW} .
    \end{equation}
    In particular, $\rho_Y=\rho_V$ if and only if $\gamma_L=0$, that is,
    $\varepsilon_{LW}=0$.
  \end{enumerate}
\end{proposition}

Proofs are available in Appendix~\ref{asec:proofs}.
Notably, the identity holds both for causal parameters and IV estimands, 
regardless of instrument validity.

The two elasticities differ due to the employment-to-wage response ratio 
$\varepsilon_{LW}$, which we refer to as the \textit{employment wedge}.
Whenever $\rho_V>0$ and $\varepsilon_{LW}>0$, we have $\rho_Y<\rho_V$, so that 
per-worker rent-sharing elasticities are larger than total rent-sharing 
elasticities whenever the employment wedge is positive.
We later interpret the empirical estimates using this identity and connect to 
theoretical models of the labor market.

\subsection{Total and Size-Normalized Instruments}

We now focus on the per-worker rent-sharing elasticity $\rho_V$ and compare the IV
estimands obtained using a total and a size-normalized instrument.
Let $Z_j^{tot}$ denote the total instrument and $Z^{pw}_j=Z_j^{tot}-S_j$ its 
size-normalized version, where $S_j$ is the normalizing scale.%
\footnote{We use $S_j$ to allow for different approaches to normalization, such 
  as using the baseline employment level ($S_j=\ell_j^{\text{pre}}$) or observed
  employment growth in panel settings ($S_j=\Delta\ell_j$), among others.}
The literature uses a variety of instruments, including 
quasi-experimental ``external'' shocks,
such as the value of a public procurement contract \citep[e.g.,][]{KroftEtAl2025}, 
the value of patent innovations \citep[e.g.,][]{kline2019patents},
or changes in world demand for a firm's products \citep[e.g.,][]{GarinSilverio2024};
and ``internal'' shocks, 
such as abrupt fluctuations in a firm's value added \citep[e.g.,][]{LMS2022}
or long-run growth in sales \citep[e.g.,][]{CCHK2018}.
For example, the log value of new patents would correspond to $Z_j^{tot}$, while 
the log patent value \textit{per worker} would correspond to $Z_j^{pw}$.

We can decompose the normalizing scale as
\begin{equation}
  \label{eq:scale-projection}
  S_j = \gamma_S Z_j^{tot} + e^S_j ,
  \quad\text{where}\quad
  \gamma_S = \frac{\Cov(S_j,Z_j^{tot})}{\Var(Z_j^{tot})}
\end{equation} 
is the coefficient of the linear projection of $S_j$ on $Z_j^{tot}$ and, 
by construction, $\Cov(Z_j^{tot},e^S_j)=0$.
The residual $e^S_j$ is the variation in the normalizing scale that is not 
predicted by the total instrument.
Then, the normalized ``per-worker instrument'' can be written as
\begin{equation}
  \label{eq:pw-instrument}
  Z^{pw}_j=(1-\gamma_S)Z_j^{tot}-e^S_j .
\end{equation}

The normalized instrument thus combines a rescaled version of $Z_j^{tot}$ with the
residual $e^S_j$, the variation in scale $S_j$ not predicted by $Z_j^{tot}$.
We expect $S_j$ to be positively related to $Z_j^{tot}$, giving $\gamma_S>0$.
When $\Cov(Z_j^{pw},Z_j^{tot})>0$ as well, we have $\gamma_S\in(0,1)$.%
\footnote{Since $\Cov(Z_j^{pw},Z_j^{tot})=(1-\gamma_S)\Var(Z_j^{tot})$,
  positive covariance between the instruments implies $\gamma_S<1$.}
If $\gamma_S=0$, the scale is uncorrelated with the total instrument and 
$S_j=e_j^S$.
When $\gamma_S=1$, the scale is equal to the total instrument plus the residual, 
leaving $Z_j^{pw}=-e_j^S$.

We now define the IV estimands.
Denote by $\rho_V^{tot}=\Cov(w_j,Z_j^{tot})/\Cov(v_j,Z_j^{tot})$ and
$\rho_V^{pw}=\Cov(w_j,Z_j^{pw})/\Cov(v_j,Z_j^{pw})$
the estimands obtained from $Z_j^{tot}$ and $Z_j^{pw}$, respectively, and let
$\rho_V^{e} = \Cov(w_j,e^S_j) / \Cov(v_j,e^S_j)$
denote the per-worker rent-sharing elasticity implied by the residual variation, 
whenever covariances with $v_j$ are not zero.

\begin{proposition}[Total and Size-Normalized IV Estimands]
  \label{prop:total-normalized-instruments}
  Suppose all three instruments have nonzero first stages:
  $\Cov(v_j,Z_j^{tot})\neq0$, $\Cov(v_j,Z_j^{pw})\neq0$, and
  $\Cov(v_j,e^S_j)\neq0$.
  Then:
  \begin{enumerate}
    \setlength{\itemsep}{0pt}
    \setlength{\parskip}{0pt}
    \setlength{\parsep}{0pt}

    \item[(i)] 
    Let $\tilde u_j = w_j - \rho_V^{tot}v_j$ denote the wage residual
    implied by $Z_j^{tot}$ where $\Cov(\tilde u_j,Z_j^{tot})=0$.
    The difference between the IV estimands obtained using the two 
    instruments is
    \begin{equation}
      \label{eq:pw-bias}
      \rho_V^{pw} - \rho_V^{tot}
        = - \frac{ \Cov(\tilde u_j, S_j) }
                 { \Cov(v_j, Z_j^{pw}) }
        = - \frac{ \Cov(\tilde u_j, e_j^S) }
                 { \Cov(v_j, Z_j^{pw}) }.
    \end{equation}

    \item[(ii)] The rent-sharing elasticity using $Z_j^{pw}$ can be decomposed as
    \begin{equation}
      \label{eq:pw-decomposition}
      \rho_V^{pw} = \omega \rho_V^{tot} + (1-\omega) \rho_V^{e},
      \quad\text{where}\quad
      \omega = \frac{(1-\gamma_S)\Cov(v_j, Z_j^{tot})}
                    {(1-\gamma_S)\Cov(v_j, Z_j^{tot}) - \Cov(v_j, e^S_j)} .
    \end{equation}
    The two instruments yield the same elasticity if and only if
    $\rho_V^e=\rho_V^{tot}$.
    If, in addition, 
    \begin{equation*}
      \gamma_S<1 , \qquad \Cov(v_j, Z_j^{tot})>0 , 
      \qquad\text{and}\qquad \Cov(v_j, e^S_j)<0 ,
    \end{equation*}
    then $\omega\in(0,1)$ and $\rho_V^{pw}$ lies between 
    $\rho_V^{e}$ and $\rho_V^{tot}$.
  \end{enumerate}
\end{proposition}

Proposition \ref{prop:total-normalized-instruments} establishes two algebraic 
results that hold for any pair of instruments $Z_j^{tot}$ and $Z_j^{pw}$.
Part (i) relates the difference between the IV estimands to the covariance 
between the normalizing scale $S_j$ and the wage residual $\tilde u_j$ implied 
by the total instrument.
Since, by construction, $\Cov(\tilde u_j, Z_j^{tot})=0$, the residual scale
variation $e_j^S$ is the only component of $S_j$ that contributes to this
covariance.
With a positive first stage ($\Cov(v_j, Z_j^{pw})>0$), the size-normalized 
instrument yields a smaller elasticity ($\rho_V^{pw}<\rho_V^{tot}$) if and only 
if the residual scale variation is positively correlated with the wage residual.

Part (ii) decomposes the estimand $\rho_V^{pw}$ into contributions from the 
total instrument and the residual component.
Under the stated sign conditions, the decomposition is a weighted average.
These conditions allow $\gamma_S=0$: even when the scale is uncorrelated with 
the total instrument and $S_j=e_j^S$, the two instruments need not yield the 
same elasticity.
When $\gamma_S=1$, Equation~\eqref{eq:pw-decomposition} gives $\omega=0$ and 
implies $\rho_V^{pw}=\rho_V^e$.
The per-worker elasticity is then determined solely by the residual variation 
in the normalizing scale.

\subsection{Characterizing Biases in IV Estimands}

We now discuss identification of the causal per-worker rent-sharing 
elasticity $\rho_V^*$.
An instrument is valid for $\rho_V^*$ when it is uncorrelated with the 
structural wage residual
\begin{equation*}
  u_j = w_j - \rho_V^*v_j .
\end{equation*}
\begin{proposition}[Bias in Rent-Sharing Estimands]
  \label{prop:iv-biases}
  For any instrument $Z_j$ with a nonzero first stage,
  $\Cov(v_j,Z_j)\neq0$, the IV estimand satisfies
  \begin{equation}
    \label{eq:instrument-bias}
    \rho_V-\rho_V^*
      =\frac{\Cov(u_j,Z_j)}{\Cov(v_j,Z_j)} .
  \end{equation}
  Thus, $\rho_V=\rho_V^*$ if and only if $\Cov(u_j,Z_j)=0$.
\end{proposition}

Next, we apply the standard result in Proposition~\ref{prop:iv-biases} to the 
total and size-normalized instruments. 
Since $Z_j^{pw}=Z_j^{tot}-S_j$, the instruments satisfy
\begin{equation}
  \label{eq:instrument-error-covariance}
  \Cov(u_j, Z_j^{pw}) = \Cov(u_j, Z_j^{tot}) - \Cov(u_j, S_j) .
\end{equation}
Below, we assume $\rho_V^*>0$ and positive first stages: 
$\Cov(v_j,Z_j^{tot})>0$ and $\Cov(v_j,Z_j^{pw})>0$.

\paragraph{Division bias.}

Suppose the total instrument is valid, $\Cov(u_j, Z_j^{tot})=0$.
Then $\rho_V^{tot}=\rho_V^*$, and Proposition~\ref{prop:iv-biases} and
Equation~\eqref{eq:instrument-error-covariance} give
\begin{equation}
  \label{eq:division-bias}
  \rho_V^{pw}-\rho_V^*
    =-\frac{\Cov(u_j,S_j)}{\Cov(v_j,Z_j^{pw})}
    =-\frac{\Cov(u_j,e_j^S)}{\Cov(v_j,Z_j^{pw})} .
\end{equation}
The second equality follows from the scale projection \eqref{eq:scale-projection} 
and the assumed validity of the total instrument.
Under validity of the total instrument, the difference
$\rho_V^{pw}-\rho_V^{tot}$ measures \textit{division bias}.
In this case, validity of the size-normalized instrument requires an additional
restriction: the normalizing scale $S_j$---or, since the total instrument is 
valid, the scale residual $e_j^S$---must be uncorrelated with the wage 
residual $u_j$.

The size-normalized instrument yields a smaller elasticity when the covariance 
between the wage residual and the residual variation in the normalizing scale 
is positive: $\Cov(u_j, e_j^S)>0$.
By the definition of $u_j$, this condition is, equivalently,
$\Cov(w_j, e_j^S) > \rho_V^* \Cov(v_j, e_j^S)$.
Since $e_j^S$ captures residual variation in employment, beyond adjustments
to the total instrument, it is natural to expect $\Cov(v_j, e_j^S) < 0$.%
\footnote{
  To be more precise, consider the case $S_j=\ell_j$, so that 
  $e_j^S = \ell_j-\gamma_S Z_j^{tot}$ and $\Cov(\ell_j,e_j^S) = \Var(e_j^S)$.
  Then, 
  $\Cov(v_j,e_j^S)=\Cov(y_j,e_j^S)-\Var(e_j^S)=(\gamma_{ye}-1)\Var(e_j^S)$,
  where $\gamma_{ye}=\Cov(y_j,e_j^S)/\Var(e_j^S)$ is the slope from 
  regressing total value added $y_j$ on $e_j^S$.
  The covariance is negative whenever $\gamma_{ye}<1$.
  This is the case, for example, under diminishing returns to labor.}
Under monopsony, we also expect $\Cov(w_j, e_j^S) \geq 0$:
employment expansions captured by the residual require higher wages to 
attract workers.
Thus, we expect $\Cov(u_j, e_j^S) > 0$ and $\rho_V^{pw} < \rho_V^*$.
When $\Cov(w_j,e_j^S)>0$, we also have that the rent-sharing elasticity 
implied by the residual is negative, $\rho_V^e<0$.
With $\gamma_S<1$, the decomposition in 
Proposition~\ref{prop:total-normalized-instruments} gives 
$\rho_V^{pw}<\rho_V^{tot}=\rho_V^*$.

Heuristically, by normalizing both value added and the instrument by an 
employment-related measure, the researcher introduces a mechanical component 
into the first-stage covariance.%
\footnote{Formally, using Equation~\eqref{eq:pw-instrument}, the first-stage 
    covariance is
    $\Cov(v_j, Z_j^{pw})
        = (1-\gamma_S)\Cov(v_j, Z_j^{tot})
        + \Cov(\ell_j, e_j^S) - \Cov(y_j, e_j^S)
    $.
    The second term arises mechanically because both value added and the 
    instrument are normalized by an employment-related measure.
    Thus, residual variation in the normalizing scale $e_j^S$ contributes 
    positively to the first-stage covariance whenever it covaries more strongly 
    with employment than with total value added.
    In this case, division bias attenuates the estimand 
    $\rho_V^{pw} = \Cov(w_j, Z_j^{pw}) / \Cov(v_j, Z_j^{pw})$  
    even if wages are uncorrelated with $e_j^S$.}
The problem is reminiscent of the division bias discussed by \citet{Borjas1980} 
in regressions of weekly hours of work on hourly wages. 
While the bias in \citet{Borjas1980} arises from measurement error in hours 
worked, the bias we describe arises from normalizing the instrument by an 
endogenous variable and can occur even when all variables are measured
without error.

\paragraph{Contamination bias.}

Suppose the size-normalized instrument is valid, $\Cov(u_j, Z_j^{pw})=0$.
Then $\rho_V^{pw}=\rho_V^*$, and
Equation~\eqref{eq:instrument-error-covariance} implies
$\Cov(u_j, Z_j^{tot})=\Cov(u_j, S_j)$.
Proposition~\ref{prop:iv-biases} gives

\begin{equation}
  \label{eq:contamination-bias}
  \rho_V^{tot}-\rho_V^*
    =\frac{\Cov(u_j, Z_j^{tot})}{\Cov(v_j, Z_j^{tot})}
    =\frac{\Cov(u_j, S_j)}{\Cov(v_j, Z_j^{tot})} .
\end{equation}
Under validity of the size-normalized instrument, the difference
$\rho_V^{tot}-\rho_V^{pw}$ measures \textit{contamination bias}.%
\footnote{Note that our use of the term ``contamination bias'' differs from that of
   \citet{GoldsmithPinkhamEtAl2024}.}
The total instrument $Z_j^{tot}$ is ``contaminated'' by other drivers of wages
beyond the demand variation of interest, which operate through the 
scale $S_j$.

As with division bias, the sign of the bias depends on the sign of 
$\Cov(u_j, S_j)$, which depends on the relative magnitudes of 
$\Cov(w_j, S_j)$ and $\rho_V^*\Cov(v_j, S_j)$.
Consider, for example, a confounding labor supply shift that correlates with 
an internal total instrument, such as firm sales.
An outward shift in labor supply is expected to increase employment, value 
added, and sales, even in the absence of a demand shock.
We expect that, as the firm moves down its labor demand curve, diminishing 
returns lower value added per worker, $\Cov(v_j, S_j)<0$, and wages fall, 
$\Cov(w_j, S_j)<0$.
If the wage response is small, for example, due to downward wage rigidity, 
then $\Cov(w_j, S_j) > \rho_V^*\Cov(v_j, S_j)$ and the total instrument will 
result in a larger elasticity, $\rho_V^{tot} > \rho_V^{pw} = \rho_V^*$.

This discussion assumes validity of the size-normalized instrument, 
$\Cov(u_j,Z_j^{pw})=0$, or equivalently 
$\Cov(u_j,Z_j^{tot})=\Cov(u_j,S_j)$: size normalization removes the 
contamination only if subtracting $S_j$ exactly cancels the covariance of the 
total instrument with $u_j$.
Normalization need not achieve this cancellation, and both instruments may be
invalid.

\paragraph{The sign of the bias.}

Provided one of the instruments is valid, it can be shown that the difference 
between the per-worker and total estimands $\rho_V^{pw}-\rho_V^{tot}$ has 
the opposite sign from $\Cov(u_j,S_j)$.%
\footnote{
  Using Equation~\eqref{eq:division-bias},
  $\rho_V^{pw}-\rho_V^{tot} = -\Cov(u_j,S_j)/\Cov(v_j,Z_j^{pw})$ when 
  $Z_j^{tot}$ is valid.
  Using Equation~\eqref{eq:contamination-bias},
  $\rho_V^{tot}-\rho_V^{pw} = \Cov(u_j,S_j)/\Cov(v_j,Z_j^{tot})$ when
  $Z_j^{pw}$ is valid.
  Thus, under positive first stages, the difference $\rho_V^{pw}-\rho_V^{tot}$ 
  has the opposite sign from $\Cov(u_j,S_j)$.
}
A negative difference implies $\Cov(u_j,S_j) > 0$ and one of the instruments 
must be invalid.
This, however, is not sufficient to distinguish between division and 
contamination bias.

\paragraph{Rent-sharing with respect to total value added.}

We expect size normalization to matter less for the rent-sharing elasticity 
with respect to total value added $\rho_Y$.
For any instrument $Z_j$, the estimands are 
$\rho_Y = \Cov(w_j, Z_j)/\Cov(y_j, Z_j)$ and 
$\rho_V = \Cov(w_j, Z_j)/\Cov(v_j, Z_j)$,
so they differ only through the first-stage covariance.
For value added per worker, residual employment is expected to lower $v_j$, so 
size normalizing the instrument increases the first-stage covariance and thus 
lowers $\rho_V^{pw}$.
For total value added, this channel is absent.
If the scale $S_j$ is positively correlated with both $y_j$ and $w_j$, then
size normalization lowers both the numerator and the first stage, and 
$\rho_Y^{tot}\approx\rho_Y^{pw}$ when they fall proportionally.

\section{Evidence}
\label{sec:evidence}

We review the literature on per-worker rent-sharing elasticities and present new
estimates using Portuguese data with both total and size-normalized instruments
in the same dataset.

\subsection{Comparing Instruments in the Literature}

We review studies that allow us to compute a rent-sharing 
elasticity with respect to a per-worker measure of firm performance.
Online Appendix~\ref{asec:lit-review-details} provides our 
selection criteria, while Online Appendix Table~\ref{tab:lit_review_studies} summarizes the collected
estimates.

\begin{figure}[htbp]
  \centering
  \caption{Pass-Through from a Per-Worker Measure of Firm Performance.}
  \label{fig:lit-review}

  \input{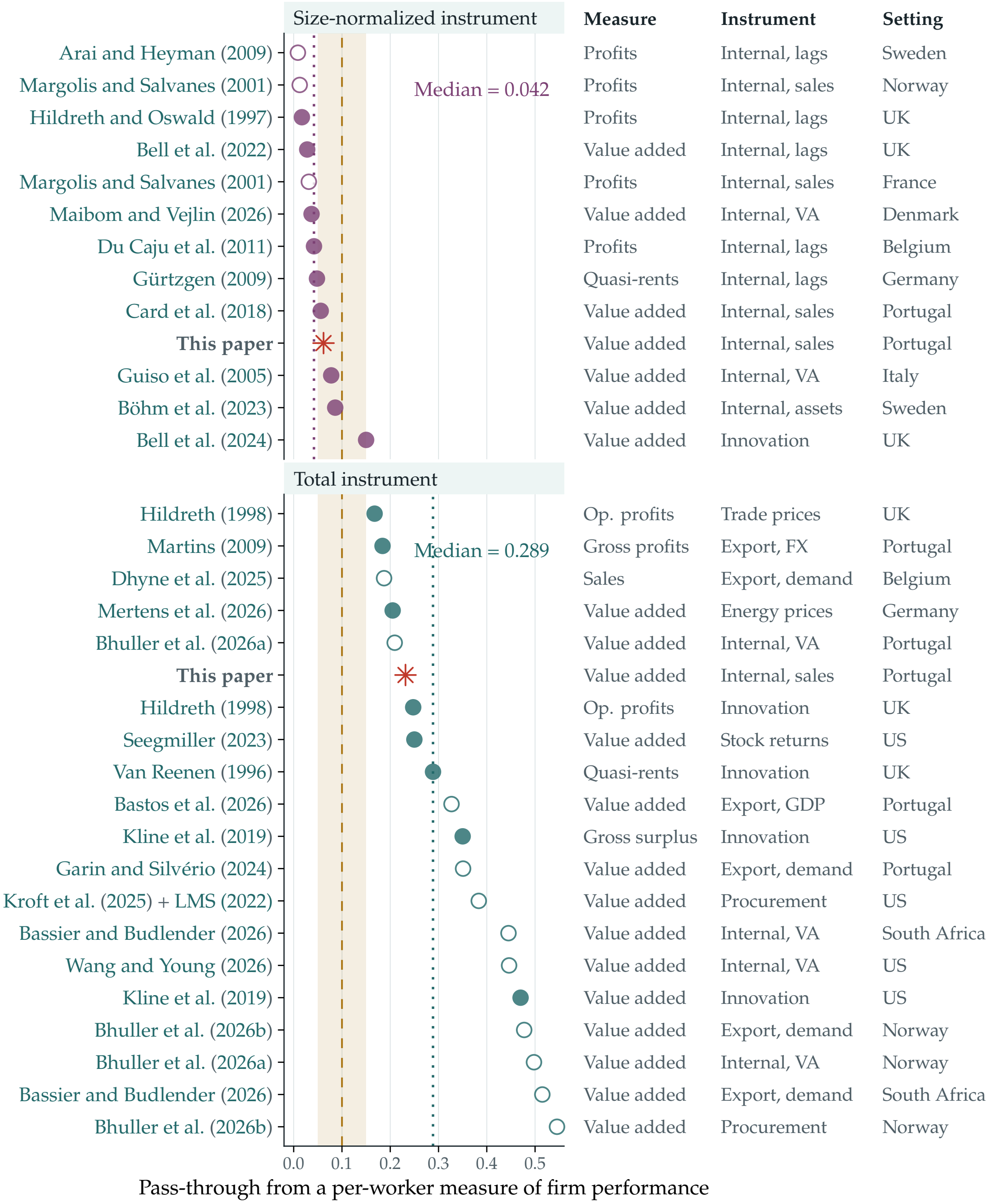}

  \par\vspace{1mm}
  \begin{minipage}{.95\linewidth}
    \footnotesize
    \setstretch{1}
    Notes:
    This figure shows estimates from the literature of the wage pass-through
    from a per-worker measure of firm performance.
    The top panel shows estimates obtained from instruments divided by own 
    employment, whereas the bottom panel shows instruments not divided by 
    employment.
    Filled markers show elasticities directly reported in the original paper, 
    whereas the hollow markers show elasticities we computed based on estimates 
    collected from the paper.
    The shaded band marks the consensus range of 0.05--0.15, and the dashed line
    the focal value of 0.1.
    Dotted lines mark the median in each panel, computed by weighting each 
    country equally.
    Red asterisks show our estimates from Table~\ref{tab:portugal_comp}.
    ``Measure'' reports the measure of firm performance,
    ``Instrument'' describes the shock instrument used,
    and ``Setting'' describes the empirical context of each study.
    ``Op.\ profits'' denotes operating profits.
  \end{minipage}
\end{figure}

Our literature review shows large differences in estimated rent-sharing 
elasticities depending on whether the shock instrument is size-normalized or 
not.
Figure~\ref{fig:lit-review} shows the estimates.
Across studies that use a size-normalized instrument, the median elasticity 
is \MedianRhoVNorm.
By comparison, across studies that do not normalize, the median elasticity 
is roughly \MedianRhoVRatio\ times as large, at \MedianRhoVNotNorm.%
\footnote{Because rent-sharing elasticities may differ across countries and 
  some countries contribute more estimates, we weight each estimate by the 
  inverse of the number of estimates from its country, so that each country 
  receives equal weight.}
In fact, all collected estimates from studies that do not normalize the 
shock instrument lie above the consensus range of 0.05--0.15 reported by 
\citet{CCHK2018}, and are as much as two to five times the focal value of 
0.1 cited in, e.g., \citet{Manning2021} and \citet{Kline2025}.

These striking differences remain even when we restrict attention to studies 
using value added per worker as the measure of firm performance. 
The medians are \MedianRhoVVAOnlyNorm\ for size-normalized instruments and 
\MedianRhoVVAOnlyNotNorm\ for total-shock instruments. %
These differences are also not fully explained by differences in the empirical 
setting, as we see similar patterns across studies from the same country 
(e.g., the UK or Germany), or across studies that use a similar research 
design (e.g., patent innovation shocks).

Figure~\ref{fig:lit-review} shows that the choice of instrument---size-normalized 
or total---has a first-order effect on the estimated rent-sharing elasticities. 
As shown in  Section~\ref{sec:framework}, our finding of a negative difference
between elasticities obtained from a size-normalized and a total instrument, 
i.e., $\hat{\rho}_V^{pw} - \hat{\rho}_V^{tot}$, suggests a positive covariance 
between the wage residual and the scale, $\Cov(\hat u_j, S_j)$. 
All else equal, at least one type of instrument may thus be invalid.

\subsection{Comparing Instruments in Portuguese Data}

We next use Portuguese data to estimate the per-worker rent-sharing elasticity 
$\rho_V$ using a size-normalized and a total instrument. 
We rely on the matched employer-employee dataset, \textit{Quadros de Pessoal}, 
linked to firm value added from the \textit{Sistema de Contas Integradas das 
Empresas}. 
We also report estimates of rent-sharing elasticities in studies by 
\citet{CCHK2018}, \citet{GarinSilverio2024},
\citet{BastosMonteiroStraume2026}, and \citet{BhullerEtAl2026}.

Following \citet{CCHK2018}, we first use a size-normalized instrument---growth 
in sales per worker---to estimate the wage pass-through with respect to 
value added per worker $\rho_V$ using a within-job design.
We regress the change in log wages for stayers on the change in log value 
added per worker at the worker's firm, instrumenting the 2005--2009 change in 
log value added per worker with the 2004--2010 change in log sales per worker. 
Alternatively, we use the same specification with a total instrument---growth in 
total sales---to estimate $\rho_V$. 
Notably, our estimates are constructed for the same target parameter, 
estimation sample and within-job design, and differ only in the choice of 
instrument.

Our estimates suggest that the pattern in Figure~\ref{fig:lit-review} is not 
driven by differences in the empirical setting, but rather by the choice of 
instrument.
As reported in Column (1) of Table~\ref{tab:portugal_comp}, \citet{CCHK2018} 
provide an estimate of \RhoVCCHKEarly\ for the per-worker rent-sharing elasticity 
$\rho_V^{pw}$ using a size-normalized instrument.
Using the same instrument, we obtain \RhoVSalesPerWorkerEarly\ in Column (2), 
close to \citeauthor{CCHK2018}'s (\citeyear{CCHK2018}) estimate.%
  \footnote{Notably, our analysis uses information on firm value added from the 
  \textit{Sistema de Contas Integradas das Empresas} (SCIE), whereas 
  \citet{CCHK2018} obtained value added from the \textit{Sistema de Analisis de 
  Balances Ibericos} (SABI) database, distributed by Bureau van Dijk. 
  As SCIE covers all Portuguese firms, our analysis uses a larger sample. 
  As in their study, we restrict the analysis to men and apply the same age and 
  experience cutoffs and wage-outlier rules.
  Online Appendix Table~\ref{tab:cchk_estimates} compares our estimates with 
  those reported by \citet{CCHK2018}, using both their cross-sectional and 
  within-job designs for 2005--2009.}
Next, we estimate the elasticity $\rho_V^{tot}$ using a total instrument: 
growth in total sales.
As shown in Column (3), the total instrument yields \RhoVTotalSalesEarly, which 
is \RhoVRatioEarly\ times as large as the estimate of \RhoVSalesPerWorkerEarly\ 
found using the size-normalized instrument. 
This pattern is robust to alternative approaches for handling extreme values, 
as shown in Online Appendix Table~\ref{tab:rentsharing_sensitivity}.%
\footnote{Our approach for handling extreme values differs from that of 
  \citet{CCHK2018}, who winsorize value added per worker, sales per worker,
  and their changes at the 2nd and 98th percentiles.
  We instead drop firms whose change in value added per worker or in sales 
  per worker falls below the 2nd or above the 98th percentile.
  We use this approach because it preserves the identity 
  \eqref{eq:agg-rentsharing} between total and per-worker rent-sharing 
  elasticities.}
Moreover, extending our analysis to later time periods in Panel A of 
Online Appendix Table~\ref{tab:rentsharing_instruments}, we find that this pattern 
persists, with large differences in the estimates of $\rho_V^{pw}$ and 
$\rho_V^{tot}$.

\begin{table}[htb!]
  \centering
  \caption{Rent-Sharing Estimates for Portugal by Type of Instrument.}
  \label{tab:portugal_comp}
  \vspace{2mm}

  \small
  \setlength{\tabcolsep}{3pt}
  \renewcommand{\arraystretch}{1.15}
  \begin{tabular}{@{}ll*{4}{c}>{\centering\arraybackslash}b{4.5em}c@{}}
    \toprule
    & & \multicolumn{2}{c}{Size-normalized}  & \multicolumn{4}{c}{Total} \\
    & & \multicolumn{2}{c}{Instrument} & \multicolumn{4}{c}{Instrument} \\
    \cmidrule(lr){3-4}\cmidrule(l){5-8}
    & & \citeauthor{CCHK2018} & This & This & \citeauthor{BhullerEtAl2026}
      & \citeauthor{GarinSilverio2024} & \citeauthor{BastosMonteiroStraume2026} \\
    & & (\citeyear{CCHK2018}) & Paper & Paper & (\citeyear{BhullerEtAl2026})
      & (\citeyear{GarinSilverio2024}) & (\citeyear{BastosMonteiroStraume2026}) \\

    & & (1) & (2)  & (3) & (4) & (5) & (6) \\
      \midrule
    Per-worker      & $\rho_V$           & $0.0560$    & $0.0618$    & $0.2316$    & $0.2092$ & $0.3509$ & $0.3269$    \\
    rent-sharing    &                    & \se{0.0160} & \se{0.0178} & \se{0.0213} &       &       &          \\
    \addlinespace
    Total           & $\rho_Y$           &          & $0.0854$    & $0.0726$    & $0.0982$ & $0.1639$ & $0.1481$    \\
    rent-sharing    &                    &          & \se{0.0251} & \se{0.0057} & \se{0.0050} &       &       \\
    \addlinespace
    Employment-wage & $\varepsilon_{LW}$ &          & $-4.48$    & $9.46$    & $5.41$ & $3.25$ & $3.69$    \\
    elasticity      &                    &          & \se{1.42} & \se{0.76} & \se{0.31} &       &       \\
    \midrule
    Instrument:     &  & Internal, & Internal, & Internal, & Internal, & Export, & Export, \\
                    &  & sales per & sales per & total     & value     & demand  & GDP \\
                    &  & worker    & worker    & sales     & added     &         &          \\
    \bottomrule
  \end{tabular}

  \par\vspace{1mm}
  \begin{minipage}{.95\linewidth}
    \footnotesize
    \setstretch{1}
    Notes:
    This table compares estimates of the rent-sharing elasticities $\rho_V$
    and $\rho_Y$ and the employment-wage elasticity $\varepsilon_{LW}$ from
    studies of Portugal, by whether the shock instrument is divided by the
    firm's own employment.
    Our estimates are the within-job estimates for 2005--2009 from
    Online Appendix Table~\ref{tab:rentsharing_instruments}.
    Estimates for \citet{BhullerEtAl2026}, \citet{GarinSilverio2024},
    and \citet{BastosMonteiroStraume2026} are implied by the reduced forms in
    Online Appendix Table~\ref{tab:passthrough_comp}.
    \citet{BastosMonteiroStraume2026} measure labor in hours.
    The estimates from \citet{BhullerEtAl2026} are for unconstrained firms.
    \citet{CCHK2018} do not report $\rho_Y$ or $\varepsilon_{LW}$.
    ``Instrument'' describes the shock instrument.
    Standard errors in parentheses are shown where the study reports one for
    the same estimate.
    For this paper standard errors are clustered by firm.
  \end{minipage}
\end{table}

Fortunately, other studies also estimate wage pass-through from demand shocks
in Portugal, using different instruments and empirical designs, which allow 
benchmarking our estimates.
\citet{BhullerEtAl2026} follow the approach in \cite{LMS2022} to construct an 
internal instrument for firm demand, using abrupt changes in firm-level value 
added, and provide estimates of the wage pass-through. 
Using their reduced-form estimates for Portugal, Column (4) of 
Table~\ref{tab:portugal_comp} shows our computed estimate of the per-worker 
rent-sharing elasticity of \RhoVPWBhullerPortugal, close to the estimate of 
\RhoVTotalSalesEarly\ in Column (3). 

A potential concern with internal instruments is that they may be correlated 
with other firm-level shocks, such as labor supply shocks, which may result 
in contamination bias in the estimates.
Two studies that have used external instruments in Portugal, which are 
arguably exogenous to firm-level labor supply shocks, are 
\citet{GarinSilverio2024} and \citet{BastosMonteiroStraume2026}. 
Using the reduced-form estimates reported in \citet{GarinSilverio2024} and 
\citet{BastosMonteiroStraume2026}, we compute estimates for the per-worker 
rent-sharing elasticity $\rho^{tot}_V$ of \RhoVPWGarinSilverio\ and 
\RhoVPWBastos, respectively, as shown in Columns (5) and (6) of 
Table~\ref{tab:portugal_comp}. 
These elasticities are even higher than those in Columns (3) and (4), resulting 
in larger differences with the estimates from size-normalized instruments in 
Columns (1) and (2).

Next, we consider differences across studies in the rent-sharing elasticity
with respect to total value added $\rho_Y$ using total and size-normalized 
instruments. 
As noted in Section \ref{sec:framework}, we expect $\rho_Y$ to be less 
sensitive to the size normalization of the instrument. 
In fact, the estimates of the total rent-sharing elasticity are similar 
across specifications using size-normalized $\rho^{pw}_Y$ and total instruments 
$\rho^{tot}_Y$, as shown in Columns (2) and (3) of Table~\ref{tab:portugal_comp}.

Assuming validity of the total-shock instrument $Z_j^{tot}$, the difference
$\hat\rho_V^{pw} - \hat\rho_V^{tot}$ measures division bias in the per-worker 
rent-sharing estimates. 
Online Appendix Table~\ref{tab:pw_decomposition} shows that the difference is 
negative, with the size-normalized instrument lowering the elasticity by 
\DivisionBiasPercentEarly\ percent in our baseline estimates for 2005--2009.
The bias originates in the residual component $e^S_j$, which accounts for 
\ResidualVarianceShareEarly\ percent of the variance of $Z^{pw}_j$.

We decompose the rent-sharing elasticity estimated using the size-normalized 
instrument $\rho_V^{pw}$ into the elasticity using the total-shock instrument 
$\rho_V^{tot}$ and the elasticity implied by the residual variation in the
normalizing scale $\rho_V^{e}$.
Following Proposition~\ref{prop:total-normalized-instruments}, we can
write $\rho_V^{pw} = \omega \rho_V^{tot} + (1-\omega)\rho_V^{e}$.
Online Appendix Table~\ref{tab:pw_decomposition} shows estimates of 
$\hat \omega = \OmegaEarly$ and $\hat \rho_V^{e} = \RhoVResEmpEarly$ 
for 2005--2009.%
\footnote{
  The conditions under which $\rho_V^{pw}$ is a weighted average of $\rho_V^{tot}$ 
  and $\rho_V^{e}$, derived in part (ii) of 
  Proposition~\ref{prop:total-normalized-instruments}, hold.
  $\hat \gamma_S = \GammaSEarly \in (0,1)$ and the residual $\hat e^S_j$ is 
  negatively related to value-added-per-worker growth, implying 
  $\omega\in(0,1)$.
  We also find that the residual $e^S_j$ is positively related to wage growth, 
  so $\hat\rho_V^{e} < 0$.
}
Given that the size-normalized instrument places a weight $1-\omega$ on the
negative elasticity $\rho_V^{e}$, the division bias 
$\rho_V^{pw}-\rho_V^{tot}=(1-\omega)(\rho_V^{e}-\rho_V^{tot})$ in Column (3) 
of Online Appendix Table~\ref{tab:pw_decomposition} is found to be large and negative.

We similarly find a negative bias in later periods.
The magnitude of the bias increases to $\DivisionBiasPercentLate$ percent in
2014--2018, driven by a decline in the weight $\omega$, showing that
the size-normalized and total shock instruments yield different conclusions 
about the evolution of rent-sharing in Portugal over time.

The size-normalized instrument imposes additional restrictions for 
identification, beyond those required for the total-shock instrument.
Imagine we have a valid total instrument $Z_j^{tot}$.
From part (ii) of Proposition~\ref{prop:total-normalized-instruments}, the 
size-normalized instrument $Z^{pw}_j$ is then valid if and only if the residual 
component $e^S_j$ is uncorrelated with the structural wage residual $u_j$ or, 
equivalently, if and only if the elasticity implied by $e^S_j$ equals the 
elasticity using the total-shock instrument, $\rho_V^{e}=\rho_V^{tot}$.
This restriction fails in Portuguese data.

Given the striking differences in rent-sharing estimates shown in 
Figure~\ref{fig:lit-review} across studies that use size-normalized instruments 
and those that do not, we expect the additional restrictions imposed by the size 
normalization not to hold in most applications.

\subsection{The Employment Wedge}

We now rely on the identity derived in Section~\ref{sec:framework_identity} to 
analyze the implied employment wedge, or employment-to-wage response ratio 
$\varepsilon_{LW}$, in estimates of total and per-worker rent-sharing 
elasticities.

Demand and supply shocks have different implications for the employment-to-wage 
response $\varepsilon_{LW}$ in canonical labor market models.
Table~\ref{tab:model_predictions} summarizes the predictions of classical 
monopsony \citep[e.g.,][]{Robinson1933,Manning2003} and right-to-manage models
\citep[e.g.,][]{Dunlop1944,NickellAndrews1983}, assuming either constant output 
elasticity or declining output elasticity.
Following a positive demand shock, the wage $W$, employment $L$, and value added 
per worker $V$ all increase in the monopsony model and in the right-to-manage 
model with declining output elasticity, implying $\varepsilon_{LW}>0$.
Under right-to-manage with constant output elasticity, value added per worker
$V$, and thus the wage $W$, do not respond to the shock, so $\varepsilon_{LW}$ 
is undefined.
By contrast, a positive supply shock reduces the wage $W$ and leads to 
higher employment $L$ in both models, resulting in $\varepsilon_{LW}<0$.%
\footnote{The employment wedge may also be zero, for example, if positive 
  shocks accrue entirely to incumbent workers' wages, as in insider-outsider 
  models \citep[e.g.,][]{LindbeckSnower1988}, or if adjustment costs or institutional 
  frictions prevent firms from adjusting employment 
  \citep[e.g.,][]{Hamermesh1989}.}

\begin{table}[!htbp]
  \centering
  \caption{Comparative Statics to Shocks in Canonical Labor Market Models.}
  \label{tab:model_predictions}
  \vspace{2mm}

  \renewcommand{\arraystretch}{1.15}
  \begin{tabular}{@{}l*{2}{*{3}{w{c}{1em}}c}}
    \toprule
    & \multicolumn{4}{c}{\shortstack{\strut Positive\\demand shock}}
    & \multicolumn{4}{c}{\shortstack{\strut Positive\\supply shock}} \\
    \cmidrule(lr){2-5}\cmidrule(lr){6-9}
    & $W$ & $L$ & $V$ & $\varepsilon_{LW}$ & $W$ & $L$ & $V$ & $\varepsilon_{LW}$ \\
    \midrule
    \textit{Monopsony}
      & $\uparrow$ & $\uparrow$ & $\uparrow$ & $+$
      & $\downarrow$ & $\uparrow$ & $\downarrow$ & $-$ \\
    \addlinespace
    \multicolumn{9}{@{}l}{\textit{Right-to-manage}} \\
    \quad Constant output elasticity
      & $=$ & $\uparrow$ & $=$ & $\cdot$
      & $\downarrow$ & $\uparrow$ & $\downarrow$ & $-$ \\
    \quad Declining output elasticity
      & $\uparrow$ & $\uparrow$ & $\uparrow$ & $+$
      & $\downarrow$ & $\uparrow$ & $\downarrow$ & $-$ \\
    \bottomrule
  \end{tabular}

  \par\vspace{1mm}
  \begin{minipage}{.95\linewidth}
    \footnotesize
    \setstretch{1}

    Notes:
    The table shows the comparative statics of the firm's mean wage ($W$),
    employment ($L$), and value added per worker ($V=Y/L$) to positive demand 
    and supply shocks in canonical labor market models. 
    The ``demand shock'' raises revenue productivity in the firm, holding other 
    parameters of the model fixed.
    The ``supply shock'' holds productivity fixed and assumes, 
    under monopsony, an outward shift in the labor supply equation and,
    under right-to-manage, a decline in the worker's outside wage.
    Arrows indicate the direction of each response, and an equality sign
    denotes a zero response. 
    The last column for each shock gives the sign of the employment-to-wage 
    response ratio $\varepsilon_{LW}$.
    A centered dot ($\cdot$) denotes an undefined ratio when the wage response 
    is zero.
    Output elasticity is the elasticity of total value added ($Y$) with respect
    to employment.
    It is constant under Cobb-Douglas technology and declines with employment 
    in the alternative case.
    The monopsony predictions hold for both technologies.
    Online Appendix~\ref{asec:theoretical-models} provides derivations.
  \end{minipage}
\end{table}

In light of these predictions, our estimates from Portugal using the 
size-normalized instrument are inconsistent with a pure labor demand shock.
Since the total elasticity $\rho_Y^{pw}$ is larger than the per-worker 
elasticity $\rho_V^{pw}$, our 2005--2009 estimates in Column~(2) of 
Table~\ref{tab:portugal_comp} imply a negative employment wedge
$\varepsilon_{LW}=\ElastLWSalesPerWorkerEarly$.
The total-shock instrument, by contrast, implies 
$\varepsilon_{LW} = \ElastLWTotalSalesEarly$, consistent with theoretical 
predictions under a positive demand shock.
Panel C of Online Appendix Table~\ref{tab:rentsharing_instruments} shows that the 
size-normalized instrument is associated with a negative employment wedge, whereas
the total instrument is associated with a positive employment wedge, in
later periods as well.
Similarly, the estimates from \citet{BhullerEtAl2026}, \citet{GarinSilverio2024}, 
and \citet{BastosMonteiroStraume2026} all show positive employment-to-wage 
responses, ranging from \ElastLWGarinSilverio\ to \ElastLWBhullerPortugal.%
\footnote{Constructing the employment-to-wage response using Equation
  \eqref{eq:agg-rentsharing} requires having estimates of two of the three 
  elasticities $\rho_V$, $\rho_Y$, and $\varepsilon_{LW}$.
  Alternatively, it requires employment $L$ and wage $W$ reduced-form responses 
  to the shock.
  As \citet{CCHK2018} only report OLS and IV estimates of the per-worker 
  rent-sharing elasticity $\rho_V^{pw}$, we unfortunately cannot compute the 
  employment-to-wage response $\varepsilon_{LW}^{pw}$ for their study.} 

Underlying the differences in estimated rent-sharing elasticities in 
Table~\ref{tab:portugal_comp} are heterogeneous reduced-form relationships 
between the instruments and employment growth.
Panel D of Online Appendix Table~\ref{tab:rentsharing_instruments} shows that the 
size-normalized instrument---growth in sales per worker---is negatively 
correlated with employment growth $\gamma_L<0$ and positively correlated with
wages $\gamma_W>0$, whereas the total instrument---growth in total sales---is
positively correlated with both, so $\gamma_L>0$ and $\gamma_W>0$.

\begin{figure}[htb!]
  \centering
  \caption{Wage Pass-Through from Total and Per-Worker Measures of Firm Performance.}
  \label{fig:passthrough_comp}

  \input{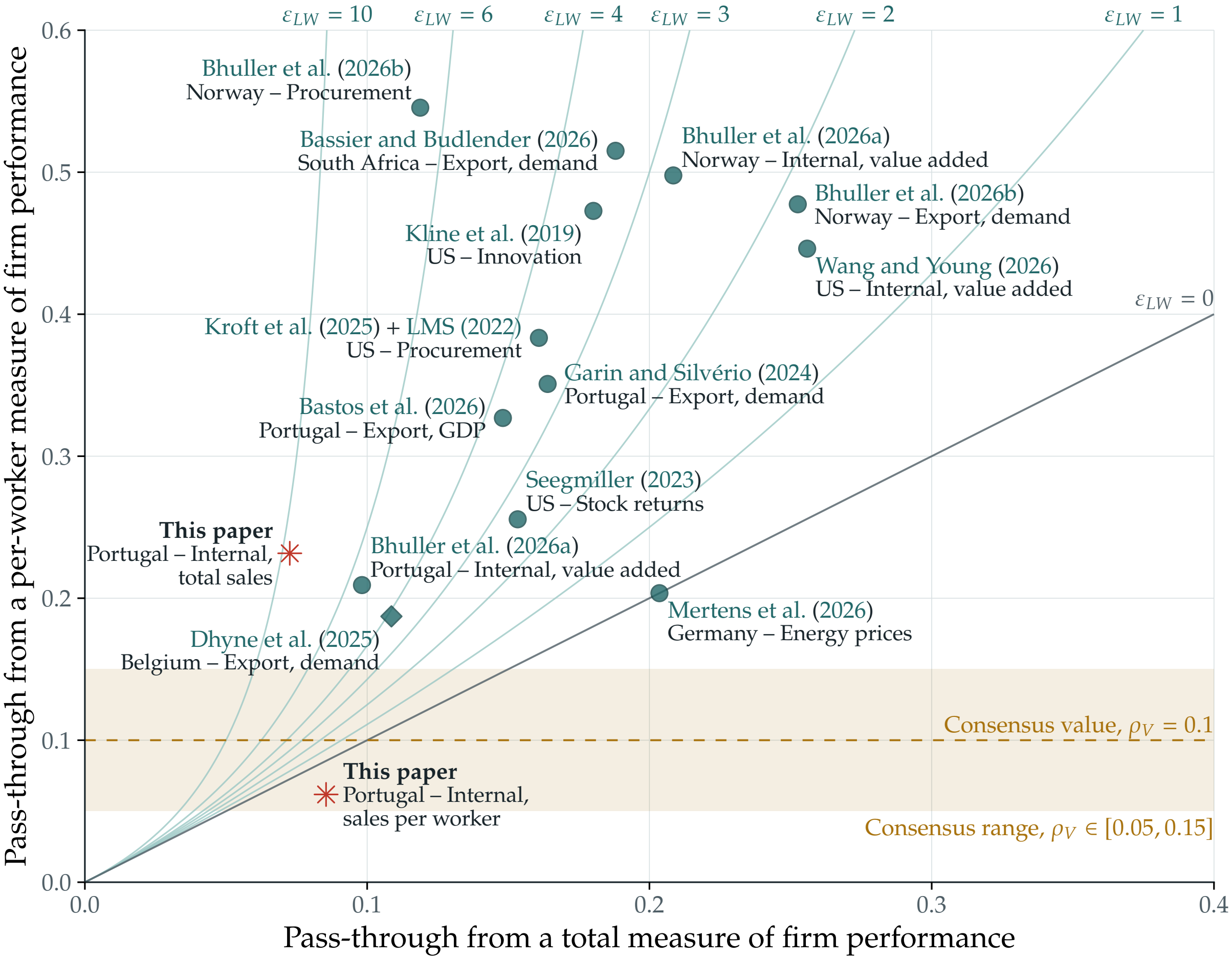}

  \par\vspace{1mm}
  \begin{minipage}{.95\linewidth}
    \footnotesize
    \setstretch{1}
    Notes:
    This figure shows wage pass-through from total rents and rents per worker.
    Circles mark estimates that use value added as the rent measure, and
    diamonds mark those that use sales.
    Online Appendix Table~\ref{tab:passthrough_comp} reports the underlying 
    reduced-form responses to the shock-instrument across studies.
    The green curves show elasticity pairs that deliver constant 
    $\varepsilon_{LW}$, using Equation~\eqref{eq:agg-rentsharing}.
    The shaded band marks the consensus range of 0.05--0.15 for the pass-through
    from value added per worker, and the dashed line the focal value of 0.1.
    Red asterisks show our estimates from Table~\ref{tab:portugal_comp}.
  \end{minipage}
\end{figure}

We reconstruct rent-sharing elasticities and the implied employment-to-wage 
response for a subset of studies in our literature review.%
\footnote{We focus on studies that allow us to reconstruct all elasticities.
  Online Appendix~\ref{asec:lit-review-details} provides more details on how we 
  compute them from reported results in the original studies.}
Figure \ref{fig:passthrough_comp} plots the rent-sharing elasticity 
with respect to value added per worker $\rho_V$ (y-axis) against the 
elasticity with respect to total value added $\rho_Y$ (x-axis).
We also plot reference curves for the pairs $(\rho_Y,\rho_V)$ that yield a 
constant employment wedge $\varepsilon_{LW}$, using the identity in 
Proposition~\ref{prop:rentsharing-employment-wedge}.
Online Appendix Table~\ref{tab:passthrough_comp} reports the underlying reduced-form
estimates and constructed elasticities.

The figure illustrates a wide variation in implied elasticities.
Excluding our own estimates, we find $\rho_Y<\rho_V$ in all cases but one, 
reflecting a positive employment response to the demand shock.
The exception is \citet{MertensEtAl2026}, who instrument value added per worker 
with an energy cost shock (analogous to a negative demand shock), and find a 
null employment response, implying $\rho_Y = \rho_V$.
The authors explicitly discuss institutional frictions that prevent German firms 
from lowering employment in response to cost increases.
The median employment-to-wage response is \ElastLWMedian\ when each country is 
given equal weight and, excluding the zero employment response from 
\citet{MertensEtAl2026}, the employment-to-wage response ranges from about 
2 to 7, consistent with a recent review of estimates of labor supply elasticities 
by \citet{CaldwellDubeNaidu2026}.

Our own estimates from Table~\ref{tab:portugal_comp}, marked with red asterisks, 
stand out in Figure~\ref{fig:passthrough_comp}.
Only the sales-per-worker estimates lie below the 45-degree line, meaning that 
$\rho_Y>\rho_V$ and the implied $\varepsilon_{LW}$ is negative.
By contrast, the estimate using the total sales instrument implies a positive 
employment-to-wage response, in line with the rest of the literature.

The positive employment-to-wage responses $\varepsilon_{LW}$ found in the 
literature review, as well as our estimates from the total-sales instrument, 
suggest that these instruments capture variation in labor demand.
However, this is not enough to distinguish between labor market models. 
While much of the monopsony literature interprets the employment wedge 
as the labor supply elasticity facing the firm
\citep[e.g.,][]{Manning2021,Kline2025,CaldwellDubeNaidu2026}, 
Table~\ref{tab:model_predictions} shows that a similar employment wedge can
arise in bargaining models.
Interpreting the employment wedge as a labor supply elasticity therefore 
requires taking a stance on the underlying model of wage setting.

\section{Discussion}
\label{sec:conclusion}

We showed that the rent-sharing elasticities with respect to total and 
per-worker rent measures are linked by the employment-to-wage elasticity, 
and that estimates based on size-normalized instruments may suffer from 
division bias.
Our evidence suggests per-worker rent-sharing elasticities are two to five 
times the consensus value of 0.1.

For future work in this area, we make two recommendations.
First, when the shock instrument is intended to shift labor demand, researchers
should avoid normalizing it by firm size as this may introduce division bias.
Researchers who normalize to limit contamination from correlated labor supply
shifts should make a case for why the normalization removes this contamination, 
which requires that subtracting the normalizing scale exactly offsets the 
covariance between the total instrument and the structural wage residual.
Second, researchers should consistently report the reduced-form responses of 
wages, value added, and employment to their preferred demand shock instrument. 
This would allow readers to compute the implied elasticities in a comparable
manner across studies, and guide a more informed discussion about the sources 
of identifying variation and the interpretation of the estimated elasticities.

\appendix
\setcounter{equation}{0}
\renewcommand{\theequation}{A\arabic{equation}}
\renewcommand{\theHequation}{appendix.\arabic{equation}}

\begin{center}
  {\Huge\bfseries Appendix\par}
\end{center}

\section{Proofs}
\label{asec:proofs}

\begin{proof}[Proof of Proposition~\ref{prop:rentsharing-employment-wedge}]
  (i)
  For every firm $j$ and shock level $d$, the accounting identity gives
  $y_j(d)=v_j(d)+\ell_j(d)$.
  Differentiating with respect to $d$ gives $y_j'(d) = v_j'(d)+\ell_j'(d)$.
  Evaluating at each firm's realized shock $d=D_j$ and taking expectations
  gives $\beta_Y^*=\beta_V^*+\beta_L^*$.
  Dividing by $\beta_W^*\neq0$ and rearranging gives
  $1/\rho_Y^* - 1/\rho_V^* = \varepsilon_{LW}^*$.
  Finally, $\rho_Y^* = \rho_V^*$ if and only if $\beta_Y^* = \beta_V^*$, 
  i.e., if and only if $\beta_L^* = 0$.

  (ii)
  Taking covariances of $y_j = v_j + \ell_j$ with $Z_j$
  and dividing by $\Var(Z_j)$ gives $\gamma_Y = \gamma_V + \gamma_L$.
  Dividing by $\gamma_W \neq 0$ and rearranging gives $1/\rho_Y-1/\rho_V=\varepsilon_{LW}$.
  Finally, $\rho_Y = \rho_V$ if and only if $\gamma_Y = \gamma_V$, i.e.,
  if and only if $\gamma_L = 0$.
\end{proof}

\begin{proof}[Proof of Proposition~\ref{prop:total-normalized-instruments}]
  By Equation~\eqref{eq:pw-instrument} and the linearity of covariances, 
  for any variable $x_j$,
  \begin{equation}
    \label{eq:pw-covariance}
    \Cov(x_j, Z^{pw}_j) = (1-\gamma_S)\,\Cov(x_j, Z_j^{tot})-\Cov(x_j, e^S_j) .
  \end{equation}

  (i)
  Since $\Cov(\tilde u_j,Z_j^{tot})=0$, Equation~\eqref{eq:pw-covariance} applied to
  $\tilde u_j$ gives $\Cov(\tilde u_j,Z^{pw}_j)=-\Cov(\tilde u_j,e^S_j)$.
  By definition $\rho_V^{pw}=\Cov(w_j,Z^{pw}_j)/\Cov(v_j,Z^{pw}_j)$,
  thus
  \begin{equation*}
    \rho_V^{pw}-\rho_V^{tot}
    =\frac{\Cov(w_j,Z^{pw}_j)-\rho_V^{tot}\Cov(v_j,Z^{pw}_j)}
          {\Cov(v_j,Z^{pw}_j)}
    =\frac{\Cov(\tilde u_j,Z^{pw}_j)}{\Cov(v_j,Z^{pw}_j)}
    =-\frac{\Cov(\tilde u_j,e^S_j)}{\Cov(v_j,Z^{pw}_j)} ,
  \end{equation*}
  which is Equation~\eqref{eq:pw-bias}.
  The second equality uses $\tilde u_j = w_j - \rho_V^{tot}v_j$.

  (ii)
  We start with the decomposition.
  Using the definitions of $\tilde u_j$ and $\rho_V^{e}$,
  $\Cov(\tilde u_j,e^S_j)=\Cov(w_j,e^S_j)-\rho_V^{tot}\Cov(v_j,e^S_j)
  =(\rho_V^{e}-\rho_V^{tot})\Cov(v_j,e^S_j)$.
  Substituting into Equation~\eqref{eq:pw-bias},
  \begin{equation*}
    \rho_V^{pw}-\rho_V^{tot}
    =-\frac{\Cov(v_j,e^S_j)}{\Cov(v_j,Z^{pw}_j)}
      \left(\rho_V^{e}-\rho_V^{tot}\right) .
  \end{equation*}
  Equation~\eqref{eq:pw-covariance} gives
  $
    \Cov(v_j,Z^{pw}_j)=(1-\gamma_S)\Cov(v_j,Z_j^{tot})-\Cov(v_j,e^S_j) ,
  $
  so the definition of $\omega$ in \eqref{eq:pw-decomposition} implies
  $\omega=(1-\gamma_S)\Cov(v_j,Z_j^{tot})/\Cov(v_j,Z^{pw}_j)$ and
  $-\Cov(v_j,e^S_j)/\Cov(v_j,Z^{pw}_j)=1-\omega$.
  Therefore,
  $\rho_V^{pw}-\rho_V^{tot}=(1-\omega)(\rho_V^{e}-\rho_V^{tot})$, which can be 
  rearranged into Equation~\eqref{eq:pw-decomposition}.
  Since $\Cov(v_j,e^S_j)\neq0$ implies $1-\omega\neq0$,
  $\rho_V^{pw}=\rho_V^{tot}$ if and only if $\rho_V^{e}=\rho_V^{tot}$.

  Next, we derive the bounds.
  If $\gamma_S < 1$ and $\Cov(v_j,Z_j^{tot})>0$, the numerator of $\omega$ 
  is positive.
  If, in addition, $\Cov(v_j,e^S_j)<0$, its denominator is strictly larger 
  than its numerator, so $0 < \omega < 1$.
  With $\omega\in(0,1)$, Equation~\eqref{eq:pw-decomposition} then
  implies that $\rho_V^{pw}$ is a convex combination of $\rho_V^{tot}$ and 
  $\rho_V^{e}$.
\end{proof}

\begin{proof}[Proof of Proposition~\ref{prop:iv-biases}]
  Substituting $w_j=\rho_V^*v_j+u_j$ into the estimand gives
  \begin{equation*}
    \rho_V
      =\frac{\Cov(w_j,Z_j)}{\Cov(v_j,Z_j)}
      =\rho_V^*+\frac{\Cov(u_j,Z_j)}{\Cov(v_j,Z_j)} .
  \end{equation*}
  Subtracting $\rho_V^*$ yields Equation~\eqref{eq:instrument-bias}.
  With a nonzero denominator, the bias is zero if and only if
  $\Cov(u_j,Z_j)=0$. 
\end{proof}

\begingroup
\setlength{\bibsep}{0pt}

\endgroup

\end{bibunit}

\clearpage
\setcounter{section}{0}
\setcounter{table}{0}
\setcounter{figure}{0}
\setcounter{equation}{0}
\setcounter{footnote}{0}
\renewcommand{\tablename}{Online Appendix Table}
\renewcommand{\figurename}{Online Appendix Figure}
\renewcommand{\theequation}{OA\arabic{equation}}
\renewcommand{\theHsection}{online.\Alph{section}}
\renewcommand{\theHtable}{online.\arabic{table}}
\renewcommand{\theHfigure}{online.\arabic{figure}}
\renewcommand{\theHequation}{online.\arabic{equation}}

\begin{bibunit}
\appendixcitekeys

\begin{center}
  {\Huge\bfseries Online Appendix for ``\papertitle''\par}
  {\Large (Not for Publication)\par}
  \vspace{3mm}
  {\large \authorBhuller \qquad \authorHermo\par}
\end{center}

\section{Literature Review Details}
\label{asec:lit-review-details}

We collect estimates from studies that estimate the effect of a shock instrument
on wages and a firm-level measure of performance, independently of whether the 
study directly reports an estimate of the rent-sharing elasticity with 
respect to a per-worker firm performance measure.
We exclude specifications when the study provides too little information to 
recover the per-worker rent-sharing elasticity or when the response of the 
per-worker performance measure to the shock (i.e., the first-stage relationship) 
is too imprecisely estimated.
We select one preferred specification per study and retain additional estimates
for distinct countries, instruments, or rent measures, when available.
We use the authors' reported per-worker rent-sharing elasticity when available, 
and otherwise compute it from the reported coefficients or reduced-form 
responses.
Figure~\ref{fig:lit-review} in the main text plots the resulting estimates of 
the wage pass-through from per-worker measures of firm performance.
Online Appendix Table~\ref{tab:lit_review_studies} lists studies included in the 
figure, along with the reported or computed estimates and their sources.

We take several steps to construct rent-sharing estimates when not directly
reported by the authors.
When a study relates log wages to rents per worker in levels, we multiply
the coefficient by mean rents per worker.
When wages and rents per worker are both in levels, we multiply the slope by 
the ratio of mean rents per worker to mean wages.
When a study reports reduced-form responses, we divide the response of log 
wages by the response of log rents per worker to the same shock. 
If the study reports the response of total rents, we obtain the per-worker
response by subtracting the response of log employment from that of log total
rents.
More specifically, the ``Details'' column in Online Appendix
Table~\ref{tab:lit_review_studies} describes the approach we take with studies 
that do not directly report a per-worker elasticity.

\paragraph{Excluded studies.}

We briefly discuss studies that we considered but ultimately excluded from our 
literature review.
First, we exclude studies that use industry-level measures of rents.
This includes, for example, \citet{AbowdLemieux1993}, who use industry-level 
trade prices as instruments and impute material costs from industry data to 
construct firm quasi-rents, 
and \citet{EstevaoTevlin2003}, who estimate wage responses to rents measured at 
the four-digit industry level. 
Second, we exclude studies instrumenting rents per worker using averages of total
rents or rents per worker at other firms, as they do not clearly fall into 
the size-normalized or total-shock instrument categories.
These include, for example, \citet{CardDevicientiMaida2014} and
\citet{BarthEtAl2016}. 
We also exclude the Danish export-shock estimates from 
\citet{AcemogluHeLeMaire2025} because the responses of value added per worker
are imprecisely estimated. 

Other studies we considered but did not include provide too little information 
to recover a firm-level rent-sharing elasticity with respect to per-worker 
rents.
For example, \citet{FagerengGuisoPistaferri2018} report rent-sharing 
elasticities with respect to total rents, but do not report employment 
responses.
\citet{Hermo2025} estimates wage responses to export-demand shocks,
and \citet{CarvalhoEtAl2024} compare winners and runners-up in close procurement
auctions. Neither study estimates a firm-level value-added response.

\paragraph{Subsample with employment responses.}

Computing the elasticities with respect to per-worker rents and total rents
and the employment-to-wage response requires additional information that our
main set of studies does not always report.
Thus, we consider a subsample of our main set of studies for which we can 
recover or reconstruct the reduced-form responses of wages, total rents, 
rents per worker, and employment to the shock instrument.
We denote these responses by $\gamma_W$, $\gamma_Y$, $\gamma_V$, and
$\gamma_L$, respectively, and compute the implied elasticities as
$\rho_Y=\gamma_W/\gamma_Y$, $\rho_V=\gamma_W/\gamma_V$, and
$\varepsilon_{LW}=\gamma_L/\gamma_W$. 
Figure~\ref{fig:passthrough_comp} in the main text plots the resulting 
elasticity estimates.
Online Appendix Table~\ref{tab:passthrough_comp} reports the underlying responses
and implied elasticities and flags estimates that combine inputs from
different samples, specifications, or sources.

\section{Theoretical Models and the Employment Wedge}
\label{asec:theoretical-models}

This appendix derives the comparative statics summarized in 
Table~\ref{tab:model_predictions}.
We consider a firm with value added production technology $Y=\Phi f(L)$, where 
$\Phi$ is revenue productivity, $f(0)=0$, $f'>0$, and $f''<0$. 
Value added per worker is $V=Y/L$.
Let
\begin{equation*}
  \alpha(L)=\frac{Lf'(L)}{f(L)}\in(0,1)
  \qquad\text{and}\qquad
  \gamma(L)=-\frac{Lf''(L)}{f'(L)}>0
\end{equation*}
denote the elasticity of value added with respect to employment and the 
absolute elasticity of its marginal product with respect to employment, 
respectively.
Following \citet{BhullerEtAl2026}, we consider two cases.
First, we assume constant elasticity $\alpha(L)=\alpha$.
Equivalently, $f(\cdot)$ takes the Cobb-Douglas form $f(L)=L^\alpha$, up to a 
scale factor absorbed in $\Phi$. 
In this case, $\gamma(L)=1-\alpha$.
Second, we assume declining elasticity, $\alpha'(L)<0$.
Since $d\ln\alpha(L)/d\ln L=1-\alpha(L)-\gamma(L)$, this is equivalent 
to $\alpha(L)+\gamma(L)>1$, corresponding to 
\citet[][Assumption~1]{BhullerEtAl2026}.
Below, we evaluate $\alpha$ and $\gamma$ at equilibrium employment. 

A demand shock is an increase in $\phi = \ln\Phi$ holding the supply side
fixed. 
For either shock, the change in value added per worker $V=\Phi f(L)/L$ satisfies
\begin{equation}
  \label{eq:app-value-per-worker}
  dv=d\phi-(1-\alpha)d\ell .
\end{equation}
The definition of a supply shock depends on the labor market model.

\subsection{Monopsony}
\label{asec:monopsony-wedge}

In the monopsony model, firms choose employment $L$ and wages $W$
subject to a labor supply constraint $L\leq H(W)$, where $H$ is the labor
supply function.
We assume that $H(W)=B W^\eta$,
where
$\eta>0$ is the constant labor supply elasticity, and
$B>0$ is a labor supply shifter.
In equilibrium, the firm hires all willing workers, so
$L=H(W)$.
Thus, the relationship between log employment and log wages is
$\ell=b+\eta w$, where $b=\ln B$.

The firm chooses employment to maximize $\Phi f(L) - W(L) L$, where
$W(L) = \left(L/B\right)^{1/\eta}$ is the equilibrium inverse labor supply 
relationship.
The standard first-order condition (FOC) can be written as 
$W = \left(\eta/(\eta+1)\right) \Phi f'(L)$.
Taking log differentials of this condition and the labor supply relationship 
gives
\begin{equation*}
  dw=d\phi-\gamma\,d\ell \quad\text{and}\quad d\ell=db+\eta\,dw .
\end{equation*}

Consider now a pure positive demand shock with $d\phi>0$ and $db=0$.
Solving these equations and using Equation~\eqref{eq:app-value-per-worker} 
gives
\begin{equation*}
  dw = \frac{1}{1+\eta\gamma}d\phi > 0,
  \qquad
  d\ell = \eta \, dw > 0,
  \qquad\text{and}\qquad
  dv=\frac{1 + \eta(\alpha+\gamma-1)}{1 + \eta\gamma} d\phi > 0.
\end{equation*}
The last inequality follows from $\alpha+\gamma\geq 1$, which holds under 
our technology assumptions of constant or declining elasticity $\alpha(L)$.
The responses of the firm wage $W$, employment $L$, and 
value added per worker $V$ to the demand shock are all positive.

Next, consider a pure positive supply shock with $db>0$ and $d\phi=0$.
Solving the same set of equations yields
\begin{equation*}
  d\ell = \frac{1}{1 + \eta\gamma} db > 0,
  \qquad
  dw = -\gamma \, d\ell < 0,
  \qquad\text{and}\qquad
  dv = -(1-\alpha) d\ell < 0.
\end{equation*}
In this case, the response of employment $L$ is positive, while the responses
of the firm wage $W$ and value added per worker $V$ are negative.

\subsection{Right-to-manage}
\label{asec:right-to-manage-wedge}

In the right-to-manage model wages and employment are determined 
in a two-stage game \citep[e.g.,][]{NickellAndrews1983}.
First, a firm and a union bargain over the wage $W$. 
Second, the firm chooses employment $L$ at the negotiated wage. 
Given $W$, the firm chooses employment to maximize
$\Phi f(L)-WL$. 
The FOC $W = \Phi f'(L)$ implicitly defines the labor demand 
function $L(W,\Phi)$.
Note that the FOC can also be written as $W = \alpha V$.

The firm and the union anticipate this employment choice when bargaining over
the wage in the first stage.
Let $W^{\mathrm{out}}>0$ be the workers' outside wage and $\Pi(W)$ the firm's 
profit at $L(W,\Phi)$. 
The union's surplus is $W - W^{\mathrm{out}}$, and the firm earns zero profits 
upon disagreement.
With union bargaining weight $\kappa\in(0,1)$, the negotiated wage maximizes
the Nash objective
$(W-W^{\mathrm{out}})^\kappa\Pi(W)^{1-\kappa}$. 
At an interior solution with positive surpluses, the FOC of the Nash problem 
yields
$$
  W = (1-\kappa)W^{\mathrm{out}} + \kappa V .
$$
Replacing $W = \alpha V$ in the equation above yields
$(\alpha-\kappa)V=(1-\kappa)W^{\mathrm{out}}$.
As the right-hand side is positive, $\alpha>\kappa$ must hold in equilibrium.
Alternatively, replacing $V = W/\alpha$ in the wage equation yields
$$
  W = \left(1 + \frac{\kappa(1-\alpha)}{\alpha-\kappa}\right) W^{\mathrm{out}} ,
$$
so the wage is a ``markup'' over the outside wage 
\citep[as in][]{BhullerEtAl2026}.
Taking log differentials of labor demand and $(\alpha-\kappa)V=(1-\kappa)W^{\mathrm{out}}$ gives
\begin{equation*}
  dw = d\phi-\gamma\,d\ell
  \quad\text{and}\quad
  dv = dw^{\mathrm{out}}
     + \frac{\alpha(\alpha+\gamma-1)}{\alpha-\kappa} d\ell 
\end{equation*}
where, in the second expression, we used $d\ln\alpha = (1 - \alpha - \gamma)d\ell$.

Consider now a pure positive demand shock with $d\phi > 0$ and 
$dw^{\mathrm{out}} = 0$. 
Equating the expression for $dv$ above with the expression from 
Equation~\eqref{eq:app-value-per-worker} yields
$$
  d\ell = \frac{\alpha-\kappa}{\alpha\gamma-\kappa(1-\alpha)} d\phi > 0 ,
$$
where the sign follows from $\alpha>\kappa$ and $\alpha+\gamma\geq 1$,
which together imply $\alpha\gamma-\kappa(1-\alpha)>0$.
Thus, employment $L$ increases under both technologies following a demand shock.
Using the wage equation above as well as Equation~\eqref{eq:app-value-per-worker} 
yields
\begin{equation*}
  dw = \frac{\kappa(\alpha+\gamma-1)}{\alpha-\kappa} d\ell,
  \qquad\text{and}\qquad
  dv = \frac{\alpha(\alpha+\gamma-1)}{\alpha-\kappa} d\ell .
\end{equation*}
With constant output elasticity, $\alpha + \gamma = 1$, and $dw=dv=0$. 
The firm wage $W$ and value added per worker $V$ do not respond to the demand 
shock in this case, as is well-known in this literature 
\citep[e.g.,][]{McDonaldSolow1981}.
With declining output elasticity, $\alpha + \gamma > 1$, so the wage $W$ and 
value added per worker $V$ both increase.

Next, consider a pure positive supply shock, which we model as a 
decrease in the outside wage $dw^{\mathrm{out}} < 0$ holding productivity fixed 
$d\phi = 0$.
Solving:
\begin{equation*}
  d\ell = -\frac{\alpha-\kappa}{\alpha\gamma-\kappa(1-\alpha)} dw^{\mathrm{out}} > 0,
  \qquad 
  dw = -\gamma \,d \ell < 0,
  \qquad\text{and}\qquad 
  dv = -(1-\alpha)d\ell < 0.
\end{equation*}
Thus, a positive supply shock increases employment $L$ and decreases the firm wage
$W$ and value added per worker $V$.

\section{Additional Tables}
\label{asec:additional-tables}

\begin{landscape}
\setstretch{1}
\setlength{\tabcolsep}{3.5pt}
\setlength{\LTcapwidth}{\linewidth}
\renewcommand{\arraystretch}{0.9}
% Text columns are centered in the header rows; the \noalign after \endlastfoot sets the body ragged right.
\def\litcolalign{\centering}
\begin{longtable}{@{}
  >{\footnotesize\litcolalign\arraybackslash}p{2.9cm}
  >{\footnotesize\litcolalign\arraybackslash}p{1.5cm}
  >{\footnotesize\litcolalign\arraybackslash}p{3.4cm}
  >{\footnotesize\litcolalign\arraybackslash}p{2.0cm}
  >{\footnotesize\centering\arraybackslash\leavevmode}p{1.05cm}
  >{\footnotesize\centering\arraybackslash\leavevmode}p{1.25cm}
  >{\footnotesize\centering\arraybackslash}p{1.45cm}
  >{\footnotesize\litcolalign\arraybackslash}p{\dimexpr\linewidth-13.55cm-14\tabcolsep\relax}
  @{}}
  \caption{Studies in the Literature Review.}
  \label{tab:lit_review_studies}
  \\
  \toprule
  & Rent & & Figure~\ref{fig:lit-review} & \multicolumn{2}{c}{\footnotesize Per-worker} & Reported & \\
  Paper & measure & Instrument & label & \multicolumn{2}{c}{\footnotesize rent-sharing} & in paper & Details \\
  \midrule
  \endfirsthead
  \caption[]{Studies in the Literature Review (continued).} \\
  \toprule
  & Rent & & Figure~\ref{fig:lit-review} & \multicolumn{2}{c}{\footnotesize Per-worker} & Reported & \\
  Paper & measure & Instrument & label & \multicolumn{2}{c}{\footnotesize rent-sharing} & in paper & Details \\
  \midrule
  \endhead
  \bottomrule
  \endfoot
  \bottomrule
  \multicolumn{8}{@{}c@{}}{%
    \begin{minipage}{.95\linewidth}
      \vspace{2mm}
      \footnotesize
      Notes:
      This table reports the estimates of wage pass-through from a per-worker
      measure of firm performance shown in Figure~\ref{fig:lit-review}.
      ``Rent measure'' reports the measure of firm performance, divided by
      employment headcount unless ``Details'' indicates otherwise.
      ``Instrument'' describes the shock instrument, and
      ``Figure~\ref{fig:lit-review} label'' reports its label in that figure.
      ``Per-worker rent-sharing'' reports the elasticity of wages with respect
      to the per-worker rent measure and its standard error, when available.
      ``Reported in paper'' indicates whether the elasticity is reported directly
      in this paper or in the cited study. For elasticities we compute from
      reported estimates, ``Details'' describes the calculation.
      Estimates and standard errors retain the authors' precision, with trailing
      zeros added when necessary to match four decimal places.
      VA denotes value added and FTE full-time-equivalent employment.
    \end{minipage}}
  \endlastfoot
  \noalign{\global\let\litcolalign\raggedright}
  This paper & Value added & 2004--2010 change in log sales per worker & Internal, sales & 0.0618 & \se{0.0178} & Yes
    & Within-job IV estimate, Portugal, 2005--2009 (Table~\ref{tab:portugal_comp}, col.~2). \\*
  This paper & Value added & 2004--2010 change in log total sales & Internal, sales & 0.2316 & \se{0.0213} & Yes
    & Within-job IV estimate, Portugal, 2005--2009 (Table~\ref{tab:portugal_comp}, col.~3). \\
  \midrule
  \citet{AraiHeyman2009} & Profits & Profits per employee in 1987 & Internal, lags & 0.0087 & \se{0.0009} & No
    & Semielasticity of 1991 log wages to four-year average profits per
      employee, 0.030 (Table~4, col.~1), times its 1991 mean, 0.29
      (Table~A2), as in the authors' footnote~8. SE scaled similarly. \\
  \addlinespace
  \citet{BassierBudlender2026} & Value added & Trade partners' GDP shift-share & Export, demand & 0.5151 & & No
    & Wage elasticity with respect to total VA, 0.188,
      divided by one minus the employment elasticity, 0.635,
      for firms unconstrained by the wage floor (Table~II, Panel~(a), col.~4). \\*
  \citet{BassierBudlender2026} & Value added & Above-median increase in total VA & Internal, VA & 0.4450 & & No
    & Same calculation for unconstrained firms using a wage elasticity of 0.186
      and an employment elasticity of 0.582 (Table~II, Panel~(a), col.~2). \\
  \addlinespace
  \citet{BastosMonteiroStraume2026} & Value added & Export destination GDP forecast errors & Export, GDP & 0.3269 & & No
    & Log hourly wage response, 0.0085 (Table~3, col.~2),
      over the log VA response, 0.0574 (Table~2, col.~6),
      minus the log hours response, 0.0314 (Table~3, col.~6). 
      The rent measure is thus per hour. \\
  \addlinespace
  \citet{BellBloomBlundell2022} & Value added & Lag of VA per worker & Internal, lags & 0.0280 & \se{0.0110} & Yes
    & IV estimate with worker-firm match fixed effects (Table~5, Panel~B, col.~3). \\
  \addlinespace
  \citet{BellBukowskiMachin2024} & Value added & Patent value per worker & Innovation & 0.1500 & \se{0.0980} & Yes
    & Pooled 1983--2016 IV estimate in first differences (Table~3, col.~2). \\
  \addlinespace
  \citet{BhullerEtAl2026}, Portugal & Value added & Short-run value added growth & Internal, VA & 0.2092 & & No
    & Stayers' log hourly wage response, 0.0299,
      over the log VA response, 0.3046,
      minus the log employment response, 0.1617, for unconstrained firms
      (Table~2, col.~3). \\
  \citet{BhullerEtAl2026}, Norway & Value added & Short-run value added growth & Internal, VA & 0.4977 & & No
    & Same calculation: wage response, 0.0547,
      over VA response, 0.2624,
      minus employment response, 0.1525 (Table~2, col.~6). \\
  \addlinespace
  \citet{BhullerDelgadoPrietoSkoda2026} & Value added & First public procurement win & Procurement & 0.5455 & & No
    & Stayers' log hourly wage response, 0.012, divided by the difference between
      the log VA response, 0.101,
      and log employment response, 0.079 (Appendix Table~C.4, col.~2). \\*
  \citet{BhullerDelgadoPrietoSkoda2026} & Value added & Foreign import demand shift-share & Export, demand & 0.4774 & & No
    & Same calculation with log responses of 0.074 for wages,
      0.293 for VA,
      and 0.138 for employment (Appendix Table~C.4, col.~3). \\
  \addlinespace
  \citet{BohmMetzgerStromberg2023} & Value added & Current log assets per worker & Internal, assets & 0.0860 & \se{0.0050} & Yes
    & Men outside finance, 1998--2017 (Table~5, col.~4). \\
  \addlinespace
  \citet{CCHK2018} & Value added & 2004--2010 change in log sales per worker & Internal, sales & 0.0560 & \se{0.0160} & Yes
    & Within-job IV estimate for stayers, 2005--2009 (Table~2, Panel~B, col.~3). \\
  \addlinespace
  \citet{DhyneEtAl2025} & Sales & Export demand shift-share & Export, demand & 0.1872 & & No
    & Four-year log mean wage (labor costs per FTE) response, 0.0240,
      over the log sales response, 0.221,
      minus the log FTE response, 0.0928 (Tables~2 and~3, col.~1). Sales per FTE. \\
  \addlinespace
  \citet{DuCajuRycxTojerow2011} & Profits & Lag of profits per employee & Internal, lags & 0.0420 & \se{0.0070} & Yes
    & 2005 estimate (Table~4).
     The same table reports annual estimates for 2000--2005 ranging from 0.034 to 0.043. \\
  \addlinespace
  \citet{GarinSilverio2024} & Value added & Export demand shift-share & Export, demand & 0.3509 & & No
    & Incumbents' log monthly wage response, 0.020 (Appendix Table~E.9, Panel~A, col.~1),
      over the log VA response, 0.122,
      minus the log employment response, 0.065 (Appendix Table~E.8, Panel~B, cols.~2 and~4). \\
  \addlinespace
  \citet{GuisoPistaferriSchivardi2005} & Value added & Residual growth in VA per worker & Internal, VA & 0.0777 & \se{0.0405} & Yes
    & Response to permanent VA per worker shocks, using beginning-of-period
      employment (Table~8, Panel~A, col.~7). \\
  \addlinespace
  \citet{Guertzgen2009} & Quasi-rents & Lags of quasi-rents per employee & Internal, lags & 0.0482 & \se{0.0022} & Yes
    & Semielasticity of 0.066 in uncovered establishments (Table~4, col.~3) times
      their mean quasi-rents per employee, 0.73. SE scaled similarly. \\
  \addlinespace
  \citet{Hildreth1998} & Operating profits & Industry trade prices by export region & Trade prices & 0.1676 & \se{0.1040} & Yes
    & Semielasticity of 0.0258 (Table~3, col.~1) times mean operating profit per
      employee, 6.497 in \pounds1,000 (Table~A1). SE scaled similarly. \\*
  & Operating profits & Technology information sources & Innovation & 0.2475 & \se{0.0832} & Yes
    & Same computation with the semielasticity of 0.0381 (Table~4, col.~1). SE scaled similarly.  \\
  \addlinespace
  \citet{HildrethOswald1997} & Profits & Lags of profits per employee & Internal, lags & 0.0170 & & Yes
    & Elasticity at mean profit per employee (Table~C1), based on Table~1, col.~2, and reported on p.~326. \\
  \addlinespace
  \citet{kline2019patents} & Value added & Initial patent allowance & Innovation & 0.4700 & & Yes
    & Reported IV elasticity (Table~VIII, Panel~B, col.~2). \\*
  & Gross surplus & Initial patent allowance & Innovation & 0.3500 & & Yes
    & Reported IV elasticity (Table~VIII, Panel~A, col.~2). \\
  \addlinespace
  \citet{KroftEtAl2025} + \citetalias{LMS2022} & Value added & Procurement auction wins & Procurement & 0.3833 & & No
    & Stayers' log earnings response, 0.023,
      over the log VA response, 0.143, from \citetalias{LMS2022} (Online Appendix Table~A.4),
      minus the log employment response, 0.083 (Table~1, DiD column). \\
  \addlinespace
  \citet{MaibomVejlin2026} & Value added & Five-year change in log VA per FTE & Internal, VA & 0.0370 & \se{0.0050} & Yes
    & IV estimate for three-year changes in log hourly wages and log VA per FTE (Table 5, ``Hourly Wages - Value Added per worker,'' col. 2).  \\
  \addlinespace
  \citet{MargolisSalvanes2001}, France & Profits
    & \multirow[t]{2}{=}{\raggedright Current and lagged sales and operating subsidies per worker}
    & Internal, sales & 0.0314 & \se{0.0196} & No
    & Earnings slope in levels, 0.1765 (Table~2, col.~V),
      times the ratio of mean profits per worker to mean earnings
      (Appendix Table~1). SE scaled similarly. \\*
  \citet{MargolisSalvanes2001}, Norway & Profits & & Internal, sales & 0.0125 & \se{0.0033} & No
    & Same calculation with a slope of 0.0271. \\
  \addlinespace
  \citet{Martins2009} & Gross profits & Exchange rate times export share & Export, FX & 0.1840 & \se{0.0186} & Yes
    & Elasticity at mean gross profits per worker (Table~5, col.~D). SE scales the
      semielasticity's SE, 0.009, by $0.184/0.089$. \\
  \addlinespace
  \citet{MertensEtAl2026} & Value added & Energy price shift-share & Energy prices & 0.2050 & \se{0.0670} & Yes
    & Reported IV estimate (Table~3, col.~4). \\
  \addlinespace
  \citet{Seegmiller2023} & Value added & Stock returns minus the risk-free rate & Stock returns & 0.2500 & & Yes
    & All workers (Table~1, Panel~E, col.~1). \\
  \addlinespace
  \citet{VanReenen1996} & Quasi-rents & Firm and industry innovation counts & Innovation & 0.2886 & \se{0.0886} & Yes
    & Static IV estimate (Table~III, row~2, col.~1). \\
  \addlinespace
  \citet{WangYoung2026} & Value added & Internal VA shock & Internal, VA & 0.4462 & & No
    & Stayers' earnings response, 0.174 (Table~3, Panel~A, col.~3),
      over the firm VA response, 0.68,
      minus the employment response, 0.29 (Figure~5, Panel~B, and Section 5.2).
      Approximated as these are percent-change responses from different samples. \\
\end{longtable} % end{tabular}: tablefill stops filling here
\end{landscape}

\clearpage
\begin{table}[!htbp]
  \centering
  \caption{Estimates of Rent-Sharing Specifications in Table 2 of \citet{CCHK2018}.}
  \label{tab:cchk_estimates}
  \vspace{2mm}
  
  \small
  \setlength{\tabcolsep}{2.5pt}
  \renewcommand{\arraystretch}{1.15}
  \begin{tabular}{@{}l*{6}{c}@{}}
    \toprule
    & \multicolumn{2}{c}{Basic} & \multicolumn{2}{c}{+ Major ind./region}
      & \multicolumn{2}{c}{+ Detailed ind./reg.} \\
    \cmidrule(lr){2-3}\cmidrule(lr){4-5}\cmidrule(lr){6-7}
    & CCHK & Ours & CCHK & Ours & CCHK & Ours \\
    & (1) & (2) & (3) & (4) & (5) & (6) \\
    \midrule
    \multicolumn{7}{@{}l}{\textit{A. Cross-sectional models (worker-years, 2005--2009)}} \\
    OLS: mean log VA per worker 
      & 0.270      & 0.334      & 0.241      & 0.316      & 0.207      & 0.301 \\
      & \se{0.017} & \se{0.009} & \se{0.015} & \se{0.006} & \se{0.011} & \se{0.007} \\
    OLS: mean log sales per worker 
      & 0.153      & 0.120      & 0.171      & 0.148      & 0.159      & 0.151 \\
      & \se{0.009} & \se{0.006} & \se{0.007} & \se{0.005} & \se{0.004} & \se{0.006} \\
    IV: mean log VA per worker
      & 0.327      & 0.308      & 0.324      & 0.307      & 0.292      & 0.302 \\
      & \se{0.014} & \se{0.012} & \se{0.011} & \se{0.010} & \se{0.008} & \se{0.010} \\
    \quad First stage & 0.475 & 0.393 & 0.541 & 0.481 & 0.562 & 0.491 \\
    \quad [$t$-stat]  & [26.19] & [37.81] & [40.72] & [61.95] & [64.38] & [55.05] \\
    \cmidrule{1-7}
    Worker-years & 2,503,336 & 3,734,553 & 2,503,336 & 3,734,553 & 2,503,336 & 3,734,553 \\
    Firms        & 62,845 & 82,295 & 62,845 & 82,295 & 62,845 & 82,295 \\
    \midrule
    \multicolumn{7}{@{}l}{\textit{B. Within-job models (stayers, change 2005--2009)}} \\
    OLS: $\Delta$ log VA per worker 
      & 0.041      & 0.052      & 0.039      & 0.046      & 0.034      & 0.039 \\
      & \se{0.006} & \se{0.008} & \se{0.005} & \se{0.005} & \se{0.003} & \se{0.004} \\
    OLS: $\Delta$ log sales per worker 
      & 0.015      & 0.007      & 0.014      & 0.013      & 0.013      & 0.010 \\
      & \se{0.005} & \se{0.014} & \se{0.004} & \se{0.006} & \se{0.003} & \se{0.005} \\
    IV: $\Delta$ log VA per worker 
      & 0.061      & 0.093      & 0.059      & 0.076      & 0.056      & 0.062 \\
      & \se{0.018} & \se{0.025} & \se{0.017} & \se{0.019} & \se{0.016} & \se{0.018} \\
    \quad First stage & 0.221 & 0.245 & 0.217 & 0.238 & 0.209 & 0.234 \\
    \quad [$t$-stat]  & [11.82] & [19.11] & [13.98] & [19.58] & [18.63] & [20.78] \\
    \cmidrule{1-7}
    Stayers & 284,071 & 414,158 & 284,071 & 414,158 & 284,071 & 414,158 \\
    Firms   & 44,661 & 54,422 & 44,661 & 54,422 & 44,661 & 54,422 \\
    \bottomrule
  \end{tabular}

  \par\vspace{1mm}
  \begin{minipage}{.95\linewidth}
    \footnotesize
    \setstretch{1}
    Notes: 
    This table shows estimates of rent-sharing elasticities using the 
    specifications in Table 2 of \citet{CCHK2018} (CCHK). 
    Odd columns show the original estimates from CCHK, while even columns show 
    our estimates.
    Following CCHK, we use men aged 19--65 at firms with positive value added 
    in every year of 2005--2009 and positive sales in every year of 2004--2010.
    Panel B further restricts to men aged 19--61 in 2005 who stay at the same
    firm in every year of 2005--2009.
    Panel A shows cross-sectional estimates using time averages of worker-years. 
    The instrument for value added per worker is log sales per worker, averaged 
    over 2004--2010.
    Panel B shows within-job estimates using changes in worker wages and 
    their firm's value added per worker between 2005 and 2009.
    The instrument in this case is the change in log sales per worker
    between 2004 and 2010. 
    We use QP sales for the instrument and SCIE sales for OLS.
    CCHK winsorize value added per worker, sales per worker, and their changes 
    at the 2nd and 98th percentiles.
    We instead drop firms whose value added per worker or sales per worker falls 
    outside the 2nd and 98th percentiles, using time averages in Panel A and 
    changes in Panel B.
    Standard errors in parentheses are clustered by firm.
  \end{minipage}
\end{table}

\clearpage
\begin{table}[!htbp]
  \centering
  \caption{Sensitivity to Extreme Values: Within-Job Models, 2005--2009.}
  \label{tab:rentsharing_sensitivity}
  \vspace{2mm}

  \small
  \setlength{\tabcolsep}{4pt}
  \renewcommand{\arraystretch}{1.1}
  \begin{tabular}{@{}p{.37\linewidth}c*{4}{c}r@{}}
    \toprule
    & & \multicolumn{4}{c}{Instrument} & \\
    \cmidrule(lr){3-6}
    Specification & Quantity & \multicolumn{2}{c}{Sales per worker} & \multicolumn{2}{c}{Total sales} & Obs. \\
    \midrule
    \multirow{2}{=}{\raggedright (a) Drop VA and sales per worker \newline tails, 2\% (baseline)}
      & $\rho_V$ & 0.0618 & \se{0.0178} & 0.2316 & \se{0.0213} & \multirow{2}{*}{414,158} \\
      & $\rho_Y$ & 0.0854 & \se{0.0251} & 0.0726 & \se{0.0057} & \\
    \addlinespace
    \multirow{2}{=}{\raggedright (b) Instruments and VA per worker\newline winsorized (CCHK)}
      & $\rho_V$ & 0.0455 & \se{0.0166} & 0.2103 & \se{0.0159} & \multirow{2}{*}{437,723} \\
      & $\rho_Y$ & 0.0469 & \se{0.0171} & 0.0723 & \se{0.0052} & \\
    \addlinespace
    \multirow{2}{=}{\raggedright (c) No winsorization or tail exclusions}
      & $\rho_V$ & 0.0487 & \se{0.0215} & 0.1575 & \se{0.0211} & \multirow{2}{*}{437,723} \\
      & $\rho_Y$ & 0.0596 & \se{0.0266} & 0.0641 & \se{0.0077} & \\
    \midrule
    \multirow{2}{=}{\raggedright (d) Drop employment tails, 2\%}
      & $\rho_V$ & 0.0511 & \se{0.0230} & 0.1420 & \se{0.0203} & \multirow{2}{*}{429,959} \\
      & $\rho_Y$ & 0.0571 & \se{0.0259} & 0.0685 & \se{0.0090} & \\
    \addlinespace
    \multirow{2}{=}{\raggedright (e) Drop VA-per-worker tails, 2\%}
      & $\rho_V$ & 0.0588 & \se{0.0279} & 0.2040 & \se{0.0295} & \multirow{2}{*}{429,886} \\
      & $\rho_Y$ & 0.0750 & \se{0.0364} & 0.0709 & \se{0.0088} & \\
    \addlinespace
    \multirow{2}{=}{\raggedright (f) Drop sales-per-worker tails, 2\%}
      & $\rho_V$ & 0.0528 & \se{0.0147} & 0.1835 & \se{0.0166} & \multirow{2}{*}{421,225} \\
      & $\rho_Y$ & 0.0693 & \se{0.0196} & 0.0666 & \se{0.0052} & \\
    \addlinespace
    \multirow{2}{=}{\raggedright (g) Drop total-sales tails, 2\%}
      & $\rho_V$ & 0.0342 & \se{0.0162} & 0.1748 & \se{0.0177} & \multirow{2}{*}{421,011} \\
      & $\rho_Y$ & 0.0629 & \se{0.0299} & 0.0680 & \se{0.0061} & \\
    \addlinespace
    \multirow{2}{=}{\raggedright (h) Drop all five variables' tails, 2\%}
      & $\rho_V$ & 0.0622 & \se{0.0189} & 0.2126 & \se{0.0218} & \multirow{2}{*}{403,861} \\
      & $\rho_Y$ & 0.0865 & \se{0.0266} & 0.0798 & \se{0.0073} & \\
    \midrule
    \multirow{2}{=}{\raggedright (i) Both sales instruments\newline winsorized, 2\%}
      & $\rho_V$ & 0.0384 & \se{0.0140} & 0.1775 & \se{0.0145} & \multirow{2}{*}{437,723} \\
      & $\rho_Y$ & 0.0469 & \se{0.0171} & 0.0723 & \se{0.0052} & \\
    \addlinespace
    \multirow{2}{=}{\raggedright (j) VA and sales per worker\newline winsorized, 2\%}
      & $\rho_V$ & 0.0523 & \se{0.0158} & 0.1751 & \se{0.0236} & \multirow{2}{*}{437,723} \\
      & $\rho_Y$ & 0.0618 & \se{0.0188} & 0.0641 & \se{0.0077} & \\
    \bottomrule
  \end{tabular}

  \par\vspace{1mm}
  \begin{minipage}{.98\linewidth}
    \footnotesize
    \setstretch{1}
    Notes:
    The table reports within-job 2SLS wage elasticities with respect to value
    added per worker ($\rho_V$) and total value added ($\rho_Y$) over
    2005--2009.
    The instruments are the log changes in QP sales per worker and total QP
    sales over 2004--2010.
    All models control for a quadratic in experience, education, detailed
    industry, and region.
    Row (a) drops firms if the raw log change in value added per worker or
    sales per worker falls below its 2nd or above its 98th percentile across
    firms.
    Row (b) follows CCHK by winsorizing annual log value added per worker and
    both annual log sales measures at the 2nd and 98th percentiles, then
    winsorizing the resulting changes at the same percentiles.
    Row (c) uses raw log changes for all firms.
    Rows (d) through (g) apply the exclusion rule in (a) to employment, value
    added per worker, sales per worker, and total sales, respectively.
    Row (h) drops firms in either tail of any of these four changes or of
    the change in log total value added.
    Row (i) applies the procedure in (b) only to the two sales instruments.
    Row (j) retains all firms and winsorizes only the raw log changes in
    value added per worker and sales per worker at the cutoffs in (a).
    In all rows, the explanatory variable for $\rho_Y$, the log change in
    total value added, is not winsorized.
    Observations (``Obs.'') show the number of stayers.
    Standard errors in parentheses are clustered by firm.
  \end{minipage}
\end{table}

\clearpage
\begin{table}[!htbp]
  \centering
  \caption{Implied Rent-Sharing and Employment-Wage Elasticities:
           Sales per Worker and Total Sales Instruments.}
  \label{tab:rentsharing_instruments}
  \vspace{2mm}
  
  \setlength{\tabcolsep}{4pt}
  \renewcommand{\arraystretch}{1.15}
  \begin{tabular}{@{}w{l}{6em}w{c}{5em}*{2}{r}@{\hspace{18pt}}*{2}{r}@{}}
    \toprule
    & & \multicolumn{4}{c}{Instrument} \\
    \cmidrule(l){3-6}
    Period & Quantity & \multicolumn{2}{c}{Sales per worker} & \multicolumn{2}{c}{Total sales} \\
    \midrule
    \multicolumn{6}{@{}l}{\textit{A. Per-worker rent-sharing elasticity}} \\
    2005--2009 & $\rho_V$ & $0.0618$ & \se{0.0178} & $0.2316$ & \se{0.0213} \\
    2009--2013 & $\rho_V$ & $0.0255$ & \se{0.0130} & $0.1597$ & \se{0.0213} \\
    2014--2018 & $\rho_V$ & $0.0325$ & \se{0.0105} & $0.2741$ & \se{0.0202} \\
    \cmidrule{1-6}
    \multicolumn{6}{@{}l}{\textit{B. Total rent-sharing elasticity}} \\
    2005--2009 & $\rho_Y$ & $0.0854$ & \se{0.0251} & $0.0726$ & \se{0.0057} \\
    2009--2013 & $\rho_Y$ & $0.0300$ & \se{0.0153} & $0.0508$ & \se{0.0064} \\
    2014--2018 & $\rho_Y$ & $0.0513$ & \se{0.0166} & $0.0742$ & \se{0.0043} \\
    \cmidrule{1-6}
    \multicolumn{6}{@{}l}{\textit{C. Employment-wage elasticity}} \\
    2005--2009 & $\varepsilon_{LW}$ & $-4.48$ & \se{1.42} & $9.46$ & \se{0.76} \\
    2009--2013 & $\varepsilon_{LW}$ & $-5.88$ & \se{3.53} & $13.41$ & \se{1.68} \\
    2014--2018 & $\varepsilon_{LW}$ & $-11.32$ & \se{3.89} & $9.83$ & \se{0.60} \\
    \cmidrule{1-6}
    \multicolumn{6}{@{}l}{\textit{D. Reduced forms: wages, total VA, VA per worker, and employment}} \\
    2005--2009 & $\gamma_W$ & $0.0145$ & \se{0.0041} & $0.0341$ & \se{0.0027} \\
               & $\gamma_Y$ & $0.1691$ & \se{0.0136} & $0.4697$ & \se{0.0093} \\
               & $\gamma_V$ & $0.2338$ & \se{0.0113} & $0.1472$ & \se{0.0076} \\
               & $\gamma_L$ & $-0.0647$ & \se{0.0087} & $0.3225$ & \se{0.0074} \\
    2009--2013 & $\gamma_W$ & $0.0075$ & \se{0.0038} & $0.0255$ & \se{0.0031} \\
               & $\gamma_Y$ & $0.2511$ & \se{0.0152} & $0.5016$ & \se{0.0090} \\
               & $\gamma_V$ & $0.2954$ & \se{0.0114} & $0.1596$ & \se{0.0078} \\
               & $\gamma_L$ & $-0.0443$ & \se{0.0126} & $0.3420$ & \se{0.0071} \\
    2014--2018 & $\gamma_W$ & $0.0104$ & \se{0.0033} & $0.0390$ & \se{0.0023} \\
               & $\gamma_Y$ & $0.2027$ & \se{0.0148} & $0.5259$ & \se{0.0099} \\
               & $\gamma_V$ & $0.3205$ & \se{0.0107} & $0.1423$ & \se{0.0079} \\
               & $\gamma_L$ & $-0.1178$ & \se{0.0107} & $0.3835$ & \se{0.0081} \\
    \bottomrule
  \end{tabular}

  \par\vspace{1mm}
  \begin{minipage}{.95\linewidth}
    \footnotesize
    \setstretch{1}
    Notes:
    This table shows within-job estimates using either the change in log sales
    per worker or the change in log total sales as the instrument.
    All models use the sample and specification of
    Online Appendix Table~\ref{tab:cchk_estimates}, Panel B, column (6).
    The later periods apply the same restrictions, with instrument changes
    between 2008 and 2014 for 2009--2013 and between 2013 and 2019 for 2014--2018.
    Panel A shows the per-worker rent-sharing elasticity $\rho_V$,
    Panel B the total rent-sharing elasticity $\rho_Y$,
    Panel C the employment-wage elasticity $\varepsilon_{LW}$, and
    Panel D the reduced forms of wages $\gamma_W$, value added $\gamma_Y$,
    value added per worker $\gamma_V$, and employment $\gamma_L$.
    Since the elasticities are 2SLS estimates, $\rho_V=\gamma_W/\gamma_V$,
    $\rho_Y=\gamma_W/\gamma_Y$, and $\varepsilon_{LW}=\gamma_L/\gamma_W$.
    Both instruments use the same sample:
    \StayersWithinJobEarly\ stayers and \FirmsWithinJobEarly\ firms in 2005--2009,
    \StayersWithinJobMiddle\ stayers and \FirmsWithinJobMiddle\ firms in 2009--2013, and
    \StayersWithinJobLate\ stayers and \FirmsWithinJobLate\ firms in 2014--2018.
    Standard errors in parentheses are clustered by firm.
  \end{minipage}
\end{table}

\clearpage
\begin{table}[htb!]
  \centering
  \caption{Division Bias Decomposition: Sales per Worker and Total Sales Instruments.}
  \label{tab:pw_decomposition}
  \vspace{2mm}
  
  \setlength{\tabcolsep}{4pt}
  \renewcommand{\arraystretch}{1.15}
  \begin{tabular}{@{}l*{3}{c}@{\hspace{10pt}}*{2}{c}@{\hspace{10pt}}*{3}{c}@{}}
    \toprule
    & \multicolumn{3}{c}{Rent-sharing elasticity} & &
      & \multicolumn{3}{c}{Residual instrument $e^S$} \\
    \cmidrule(lr){2-4}\cmidrule(lr){7-9}
    & Total & Per-   & Division &              &        & First & Reduced & Implied \\
    & sales & worker & bias     & $S$ on $Z$   & Weight & stage & form    & elasticity \\
    & $\rho_V^{tot}$ & $\rho_V^{pw}$ & $\rho_V^{pw}-\rho_V^{tot}$ & $\gamma_S$ & $\omega$
      & $\Delta v$ & $\Delta w$ & $\rho_V^e$ \\
    Period & (1) & (2) & (3) & (4) & (5) & (6) & (7) & (8) \\
    \midrule
    2005--2009 & $0.2316$ & $0.0618$ & $-0.1698$ & $0.555$ & $0.498$ & $-0.1812$ & $0.0193$ & $-0.1066$ \\
    2009--2013 & $0.1597$ & $0.0255$ & $-0.1342$ & $0.568$ & $0.448$ & $-0.2540$ & $0.0212$ & $-0.0836$ \\
    2014--2018 & $0.2741$ & $0.0325$ & $-0.2416$ & $0.628$ & $0.332$ & $-0.2966$ & $0.0260$ & $-0.0877$ \\
    \bottomrule
  \end{tabular}

  \par\vspace{1mm}
  \begin{minipage}{.95\linewidth}
    \footnotesize
    \setstretch{1}
    Notes:
    This table decomposes the per-worker rent-sharing elasticity following
    Proposition~\ref{prop:total-normalized-instruments}.
    All models use the sample and specification of Online Appendix
    Table~\ref{tab:rentsharing_instruments}.
    The instruments $Z^{tot}$ and $Z^{pw}$ are the changes in log total sales
    and log sales per worker between 2004 and 2010, 2008 and 2014, and 
    2013 and 2019, respectively.
    The scale $S=Z^{tot}-Z^{pw}$ is then the change over the window used to 
    define the instrument.
    Columns (1) and (2) repeat the estimates of $\rho_V$ in Panel A of Online Appendix
    Table~\ref{tab:rentsharing_instruments}, and column (3) shows their 
    difference.
    Column (4) shows the coefficient from regressing $S$ on $Z^{tot}$, and
    column (5) the weight $\omega$ in Equation~\eqref{eq:pw-decomposition}.
    Columns (6) and (7) show the coefficients from regressing value added per
    worker growth $\Delta v$ and wage growth $\Delta w$ on the residual $e^S$ in
    Equation~\eqref{eq:scale-projection}, and column (8) shows their ratio.
    All covariances are computed after partialling out the controls.
  \end{minipage}
\end{table}

\clearpage
\begin{table}[htb!]
  \centering
  \caption{Reduced-Form Estimates and Implied Rent-Sharing Estimands.}
  \label{tab:passthrough_comp}
  \vspace{1mm}
  \small
  \renewcommand{\arraystretch}{0.89}
  \setlength{\defaultaddspace}{1.5pt}
  \setlength{\tabcolsep}{3pt}
  \begin{tabular}{@{}l*{7}{c}@{}}
    \toprule
    & \multicolumn{4}{c}{Reduced Forms} & \multicolumn{3}{c}{Implied Elasticities} \\
    \cmidrule(lr){2-5}\cmidrule(lr){6-8}
    & $\gamma_W$ & $\gamma_Y$ & $\gamma_V$ & $\gamma_L$
      & $\rho_Y$ & $\rho_V$ & $\varepsilon_{LW}$ \\
    \midrule
    \multicolumn{8}{@{}l}{This paper, 2005--2009} \\
    \quad Total sales IV & 0.0341 & 0.4697 & 0.1472 & 0.3225 & 0.0726 & 0.2316 & 9.46 \\
    & \se{0.0027} & \se{0.0093} & \se{0.0076} & \se{0.0074} & \se{0.0057} & \se{0.0213} & \se{0.76} \\
    \quad Sales per worker IV & 0.0145 & 0.1691 & 0.2338 & -0.0647 & 0.0854 & 0.0618 & -4.48 \\
    & \se{0.0041} & \se{0.0136} & \se{0.0113} & \se{0.0087} & \se{0.0251} & \se{0.0178} & \se{1.42} \\
    \midrule
    \citet{BassierBudlender2026}$^{*}$ & 0.1880 & 1.0000 & 0.3650$^{\dagger}$ & 0.6350 & 0.1880 & 0.5151 & 3.38 \\
    & \se{0.0104} &  & \se{0.0247} & \se{0.0247} & \se{0.0104} &  & \se{0.23} \\
    \addlinespace
    \citet{BastosMonteiroStraume2026}$^{\ddagger}$ & 0.0085 & 0.0574 & 0.0260$^{\dagger}$ & 0.0314 & 0.1481 & 0.3269 & 3.69 \\
    & \se{0.0041} & \se{0.0097} &  & \se{0.0066} &  &  &  \\
    \addlinespace
    \multicolumn{8}{@{}l}{\citet{BhullerEtAl2026}} \\
    \quad Portugal & 0.0299 & 0.3046 & 0.1429$^{\dagger}$ & 0.1617 & 0.0982 & 0.2092 & 5.41 \\
    & \se{0.0016} & \se{0.0071} &  & \se{0.0083} & \se{0.0050} &  & \se{0.31} \\
    \quad Norway & 0.0547 & 0.2624 & 0.1099$^{\dagger}$ & 0.1525 & 0.2085 & 0.4977 & 2.79 \\
    & \se{0.0022} & \se{0.0128} &  & \se{0.0109} & \se{0.0080} &  & \se{0.18} \\
    \addlinespace
    \multicolumn{8}{@{}l}{\citet{BhullerDelgadoPrietoSkoda2026}, Norway} \\
    \quad Procurement & 0.0120 & 0.1010 & 0.0220$^{\dagger}$ & 0.0790 & 0.1188 & 0.5455 & 6.58 \\
    & \se{0.0030} & \se{0.0100} &  & \se{0.0070} &  &  &  \\
    \quad Export demand & 0.0740 & 0.2930 & 0.1550$^{\dagger}$ & 0.1380 & 0.2526 & 0.4774 & 1.86 \\
    & \se{0.0160} & \se{0.0520} &  & \se{0.0350} &  &  &  \\
    \addlinespace
    \citet{DhyneEtAl2025}$^{\P}$ & 0.0240 & 0.2210 & 0.1282$^{\dagger}$ & 0.0928 & 0.1086 & 0.1872 & 3.87 \\
    & \se{0.0128} & \se{0.0283} &  & \se{0.0176} &  &  & \se{2.39} \\
    \addlinespace
    \citet{GarinSilverio2024} & 0.0200 & 0.1220 & 0.0570$^{\dagger}$ & 0.0650 & 0.1639 & 0.3509 & 3.25 \\
    & \se{0.0100} & \se{0.0400} &  & \se{0.0290} &  &  &  \\
    \addlinespace
    \citet{kline2019patents}$^{\S}$ & 0.0640 & 0.3555$^{\dagger}$ & 0.1355 & 0.2200 & 0.1801 & 0.4727 & 3.44 \\
    & \se{0.0272} &  & \se{0.0452} & \se{0.0900} &  & \se{0.2650} &  \\
    \addlinespace
    \citet{KroftEtAl2025}$^{\ddagger}$ & 0.0230 & 0.1430 & 0.0600$^{\dagger}$ & 0.0830 & 0.1608 & 0.3833 & 3.61 \\
    & \se{0.0060} & \se{0.0390} &  & \se{0.0190} &  &  &  \\
    \addlinespace
    \citet{MertensEtAl2026} & -0.0230 & -0.1130 & -0.1130 & 0.0000 & 0.2035 & 0.2035 & 0.00 \\
    & \se{0.0080} & \se{0.0200} & \se{0.0200} & \se{0.0050} &  & \se{0.0670} &  \\
    \addlinespace
    \citet{Seegmiller2023}$^{\ddagger}$ & 0.0460 & 0.3000$^{\dagger}$ & 0.1800 & 0.1200 & 0.1533 & 0.2556 & 2.61 \\
    & \se{0.0036} &  & \se{0.0170} & \se{0.0095} &  &  & \se{0.30} \\
    \addlinespace
    \citet{WangYoung2026}$^{\ddagger\S}$ & 0.1740 & 0.6800 & 0.3900$^{\dagger}$ & 0.2900 & 0.2559 & 0.4462 & 1.67 \\
    & \se{0.0010} &  &  &  &  &  &  \\
    \bottomrule
  \end{tabular}
  \par\vspace{1mm}
  \begin{minipage}{\linewidth}
    \footnotesize
    \setstretch{1}
    Notes:
    This table shows the reduced-form responses of wages ($W$), total value added ($Y$),
    value added per worker ($V$), and employment ($L$) to demand shocks, along with
    the implied elasticities in Figure~\ref{fig:passthrough_comp}.
    Reported estimates and standard errors (in parentheses) retain the authors'
    precision, with trailing zeros added as needed to show four decimal places
    (two for the employment-wage elasticity).
    The top panel reproduces our 2005--2009 estimates from Online Appendix
    Table~\ref{tab:rentsharing_instruments}. The bottom panel reports estimates from
    the literature. Online Appendix~\ref{asec:lit-review-details} provides further
    details.
    $^{*}$Total value added response normalized to one.
    $^{\dagger}$Constructed from $\gamma_Y=\gamma_V+\gamma_L$.
    $^{\ddagger}$Samples, specifications, or sources differ. 
    \citet{BastosMonteiroStraume2026} measure labor in hours.
    The value added response for \citet{KroftEtAl2025} is drawn from \citet{LMS2022}.
    $^{\S}$Proportional changes approximate log changes.
    \citet{WangYoung2026} divide each outcome's change by its absolute value
    in the year before the shock. On this scale, the total value added response
    minus the employment response ($0.68-0.29=0.39$) approximates the response
    of value added per worker.
    $^{\P}$The rent measure $Y$ is sales and $V$ is sales per full-time-equivalent worker.
  \end{minipage}
\end{table}

\clearpage
\begingroup
\renewcommand{\refname}{Online Appendix References}
\setlength{\bibsep}{0pt}

\endgroup

\end{bibunit}


\begin{thebibliography}{43}
\providecommand{\natexlab}[1]{#1}
\providecommand{\url}[1]{\texttt{#1}}
\expandafter\ifx\csname urlstyle\endcsname\relax
  \providecommand{\doi}[1]{doi: #1}\else
  \providecommand{\doi}{doi: \begingroup \urlstyle{rm}\Url}\fi

\bibitem[Abowd and Lemieux(1993)]{AbowdLemieux1993}
Abowd, J.~M. and Lemieux, T.
\newblock The effects of product market competition on collective bargaining
  agreements: The case of foreign competition in {C}anada.
\newblock \emph{Quarterly Journal of Economics}, 108\penalty0 (4):\penalty0
  983--1014, 1993.

\bibitem[Arai and Heyman(2009)]{AraiHeyman2009}
Arai, M. and Heyman, F.
\newblock Microdata evidence on rent-sharing.
\newblock \emph{Applied Economics}, 41\penalty0 (23):\penalty0 2965--2976,
  2009.

\bibitem[Bassier and Budlender(2026)]{BassierBudlender2026}
Bassier, I. and Budlender, J.
\newblock When do employers share? {Rent} sharing, monopsony and minimum wages.
\newblock Working paper, April 29 revision, 2026.

\bibitem[Bastos et~al.(2026)Bastos, Monteiro, and
  Straume]{BastosMonteiroStraume2026}
Bastos, P., Monteiro, N.~P., and Straume, O.~R.
\newblock The division of revenues from unexpected demand shocks.
\newblock \emph{Scandinavian Journal of Economics}, 128\penalty0 (1):\penalty0
  33--72, 2026.

\bibitem[Bell et~al.(2022)Bell, Bloom, and Blundell]{BellBloomBlundell2022}
Bell, B., Bloom, N., and Blundell, J.
\newblock Income dynamics in the {United Kingdom} and the impact of the
  {Covid-19} recession.
\newblock \emph{Quantitative Economics}, 13\penalty0 (4):\penalty0 1849--1878,
  2022.

\bibitem[Bell et~al.(2024)Bell, Bukowski, and Machin]{BellBukowskiMachin2024}
Bell, B., Bukowski, P., and Machin, S.
\newblock The decline in rent sharing.
\newblock \emph{Journal of Labor Economics}, 42\penalty0 (3):\penalty0
  683--716, 2024.

\bibitem[Berger et~al.(2022)Berger, Herkenhoff, and Mongey]{BHM2022}
Berger, D., Herkenhoff, K., and Mongey, S.
\newblock Labor market power.
\newblock \emph{American Economic Review}, 112\penalty0 (4):\penalty0
  1147--1193, 2022.

\bibitem[Bhuller et~al.(2026{\natexlab{a}})Bhuller, Delgado-Prieto, Hermo, and
  Lorentzen]{BhullerEtAl2026}
Bhuller, M., Delgado-Prieto, L., Hermo, S., and Lorentzen, L.
\newblock Wage-setting constraints and firm responses to demand shocks.
\newblock Working paper, November 9 revision, 2026{\natexlab{a}}.

\bibitem[Bhuller et~al.(2026{\natexlab{b}})Bhuller, Delgado-Prieto, and
  {\v{S}}koda]{BhullerDelgadoPrietoSkoda2026}
Bhuller, M., Delgado-Prieto, L., and {\v{S}}koda, S.
\newblock Perks under pressure? {Demand} shocks and firm provision of workplace
  amenities.
\newblock Working paper, November 2026 version, November 2026{\natexlab{b}}.

\bibitem[B{\"o}hm et~al.(2023)B{\"o}hm, Metzger, and
  Str{\"o}mberg]{BohmMetzgerStromberg2023}
B{\"o}hm, M.~J., Metzger, D., and Str{\"o}mberg, P.
\newblock {``Since You're So Rich, You Must Be Really Smart''}: Talent, rent
  sharing, and the finance wage premium.
\newblock \emph{Review of Economic Studies}, 90\penalty0 (5):\penalty0
  2215--2260, 2023.

\bibitem[Borjas(1980)]{Borjas1980}
Borjas, G.~J.
\newblock The relationship between wages and weekly hours of work: The role of
  division bias.
\newblock \emph{Journal of Human Resources}, 15\penalty0 (3):\penalty0
  409--423, 1980.

\bibitem[Brown and Ashenfelter(1986)]{BrownAshenfelter1986}
Brown, J.~N. and Ashenfelter, O.
\newblock Testing the efficiency of employment contracts.
\newblock \emph{Journal of Political Economy}, 94\penalty0 (3, Part
  2):\penalty0 S40--S87, 1986.

\bibitem[Caldwell et~al.(2026)Caldwell, Dube, and Naidu]{CaldwellDubeNaidu2026}
Caldwell, S., Dube, A., and Naidu, S.
\newblock Monopsony makes it big.
\newblock \emph{Journal of Economic Literature}, 2026.
\newblock Forthcoming.

\bibitem[Card et~al.(2018)Card, Cardoso, Heining, and Kline]{CCHK2018}
Card, D., Cardoso, A.~R., Heining, J., and Kline, P.
\newblock Firms and labor market inequality: Evidence and some theory.
\newblock \emph{Journal of Labor Economics}, 36\penalty0 (S1):\penalty0
  S13--S70, 2018.

\bibitem[Criscuolo et~al.(2021)Criscuolo, Hijzen, Koelle, Schwellnus, Barth,
  Chen, Fabling, Fialho, Garloff, Grabska, Kambayashi, Lankester, Murak{\"o}zy,
  Nordstr{\"o}m~Skans, Nurmi, Stadler, Upward, and Zwysen]{Criscuolo2021}
Criscuolo, C., Hijzen, A., Koelle, M., Schwellnus, C., Barth, E., Chen, W.-H.,
  Fabling, R., Fialho, P., Garloff, A., Grabska, K., Kambayashi, R., Lankester,
  V., Murak{\"o}zy, B., Nordstr{\"o}m~Skans, O., Nurmi, S., Stadler, B.,
  Upward, R., and Zwysen, W.
\newblock The firm-level link between productivity dispersion and wage
  inequality: A symptom of low job mobility?
\newblock Science, Technology and Industry Working Papers 2021/02, OECD, 2021.

\bibitem[Dhyne et~al.(2025)Dhyne, Kikkawa, Komatsu, Mogstad, and
  Tintelnot]{DhyneEtAl2025}
Dhyne, E., Kikkawa, A.~K., Komatsu, T., Mogstad, M., and Tintelnot, F.
\newblock Firm responses and wage effects of foreign demand shocks with fixed
  labor costs and monopsony.
\newblock \emph{American Economic Review}, 115\penalty0 (12):\penalty0
  4328--4368, December 2025.

\bibitem[Du~Caju et~al.(2011)Du~Caju, Rycx, and Tojerow]{DuCajuRycxTojerow2011}
Du~Caju, P., Rycx, F., and Tojerow, I.
\newblock Inter-industry wage differentials: How much does rent sharing matter?
\newblock \emph{The Manchester School}, 79\penalty0 (4):\penalty0 691--717,
  2011.

\bibitem[Dunlop(1944)]{Dunlop1944}
Dunlop, J.~T.
\newblock \emph{Wage Determination Under Trade Unions}.
\newblock Macmillan, New York, 1944.

\bibitem[Garin and Silv{\'e}rio(2024)]{GarinSilverio2024}
Garin, A. and Silv{\'e}rio, F.
\newblock How responsive are wages to firm-specific changes in labour demand?
  {Evidence} from idiosyncratic export demand shocks.
\newblock \emph{Review of Economic Studies}, 91\penalty0 (3):\penalty0
  1671--1710, 2024.

\bibitem[Goldsmith-Pinkham et~al.(2024)Goldsmith-Pinkham, Hull, and
  Koles{\'a}r]{GoldsmithPinkhamEtAl2024}
Goldsmith-Pinkham, P., Hull, P., and Koles{\'a}r, M.
\newblock Contamination bias in linear regressions.
\newblock \emph{American Economic Review}, 114\penalty0 (12):\penalty0
  4015--4051, December 2024.

\bibitem[Guiso et~al.(2005)Guiso, Pistaferri, and
  Schivardi]{GuisoPistaferriSchivardi2005}
Guiso, L., Pistaferri, L., and Schivardi, F.
\newblock Insurance within the firm.
\newblock \emph{Journal of Political Economy}, 113\penalty0 (5):\penalty0
  1054--1087, 2005.

\bibitem[G{\"u}rtzgen(2009)]{Guertzgen2009}
G{\"u}rtzgen, N.
\newblock Rent-sharing and collective bargaining coverage: Evidence from linked
  employer--employee data.
\newblock \emph{Scandinavian Journal of Economics}, 111\penalty0 (2):\penalty0
  323--349, 2009.

\bibitem[Hamermesh(1989)]{Hamermesh1989}
Hamermesh, D.~S.
\newblock Labor demand and the structure of adjustment costs.
\newblock \emph{American Economic Review}, 79\penalty0 (4):\penalty0 674--689,
  1989.

\bibitem[Hildreth(1998)]{Hildreth1998}
Hildreth, A. K.~G.
\newblock Rent-sharing and wages: Product demand or technology driven premia?
\newblock \emph{Economics of Innovation and New Technology}, 5\penalty0
  (2--4):\penalty0 199--226, 1998.

\bibitem[Hildreth and Oswald(1997)]{HildrethOswald1997}
Hildreth, A. K.~G. and Oswald, A.~J.
\newblock Rent-sharing and wages: Evidence from company and establishment
  panels.
\newblock \emph{Journal of Labor Economics}, 15\penalty0 (2):\penalty0
  318--337, 1997.

\bibitem[J{\"a}ger et~al.(2020)J{\"a}ger, Schoefer, Young, and
  Zweim{\"u}ller]{JagerEtAl2020}
J{\"a}ger, S., Schoefer, B., Young, S., and Zweim{\"u}ller, J.
\newblock Wages and the value of nonemployment.
\newblock \emph{Quarterly Journal of Economics}, 135\penalty0 (4):\penalty0
  1905--1963, 2020.

\bibitem[Kline(2025)]{Kline2025}
Kline, P.
\newblock Labor market monopsony: Fundamentals and frontiers.
\newblock In Dustmann, C. and Lemieux, T., editors, \emph{Handbook of Labor
  Economics}, volume~6, chapter~8, pages 655--728. Elsevier, 2025.

\bibitem[Kline et~al.(2019)Kline, Petkova, Williams, and
  Zidar]{kline2019patents}
Kline, P., Petkova, N., Williams, H., and Zidar, O.
\newblock Who profits from patents? {Rent}-sharing at innovative firms.
\newblock \emph{Quarterly Journal of Economics}, 134\penalty0 (3):\penalty0
  1343--1404, August 2019.

\bibitem[Kroft et~al.(2025)Kroft, Luo, Mogstad, and Setzler]{KroftEtAl2025}
Kroft, K., Luo, Y., Mogstad, M., and Setzler, B.
\newblock Imperfect competition and rents in labor and product markets: The
  case of the construction industry.
\newblock \emph{American Economic Review}, 115\penalty0 (9):\penalty0
  2926--2969, September 2025.

\bibitem[Lamadon et~al.(2022)Lamadon, Mogstad, and Setzler]{LMS2022}
Lamadon, T., Mogstad, M., and Setzler, B.
\newblock Imperfect competition, compensating differentials, and rent sharing
  in the {US} labor market.
\newblock \emph{American Economic Review}, 112\penalty0 (1):\penalty0 169--212,
  2022.

\bibitem[Lindbeck and Snower(1988)]{LindbeckSnower1988}
Lindbeck, A. and Snower, D.~J.
\newblock \emph{The Insider-Outsider Theory of Employment and Unemployment}.
\newblock MIT Press, Cambridge, MA, 1988.

\bibitem[Maibom and Vejlin(2026)]{MaibomVejlin2026}
Maibom, J. and Vejlin, R.
\newblock Passthrough of firm performance to income and employment status.
\newblock \emph{Journal of Political Economy Microeconomics}, 2026.
\newblock Forthcoming; accepted manuscript dated September 9, 2026.

\bibitem[Manning(2003)]{Manning2003}
Manning, A.
\newblock \emph{Monopsony in Motion: Imperfect Competition in Labor Markets}.
\newblock Princeton University Press, 2003.

\bibitem[Manning(2021)]{Manning2021}
Manning, A.
\newblock Monopsony in labor markets: A review.
\newblock \emph{ILR Review}, 74\penalty0 (1):\penalty0 3--26, 2021.

\bibitem[Margolis and Salvanes(2001)]{MargolisSalvanes2001}
Margolis, D.~N. and Salvanes, K.~G.
\newblock Do firms really share rents with their workers?
\newblock IZA Discussion Paper 330, Institute for the Study of Labor (IZA),
  July 2001.

\bibitem[Martins(2009)]{Martins2009}
Martins, P.~S.
\newblock Rent sharing before and after the wage bill.
\newblock \emph{Applied Economics}, 41\penalty0 (17):\penalty0 2133--2151,
  2009.

\bibitem[McDonald and Solow(1981)]{McDonaldSolow1981}
McDonald, I.~M. and Solow, R.~M.
\newblock Wage bargaining and employment.
\newblock \emph{American Economic Review}, 71\penalty0 (5):\penalty0 896--908,
  1981.

\bibitem[Mertens et~al.(2026)Mertens, Mueller, and
  Neuschaeffer]{MertensEtAl2026}
Mertens, M., Mueller, S., and Neuschaeffer, G.
\newblock Identifying rent-sharing using firms' energy input mix.
\newblock \emph{Journal of the European Economic Association}, 2026.
\newblock Advance online publication, jvag006.

\bibitem[Nickell and Andrews(1983)]{NickellAndrews1983}
Nickell, S. and Andrews, M.
\newblock Unions, real wages and employment in {Britain} 1951-79.
\newblock \emph{Oxford Economic Papers}, 35:\penalty0 183--206, 1983.

\bibitem[Robinson(1933)]{Robinson1933}
Robinson, J.
\newblock \emph{The Economics of Imperfect Competition}.
\newblock Macmillan, London, 1933.

\bibitem[Seegmiller(2023)]{Seegmiller2023}
Seegmiller, B.
\newblock Valuing labor market power: The role of productivity advantages.
\newblock Working paper, December revision, 2023.

\bibitem[Van~Reenen(1996)]{VanReenen1996}
Van~Reenen, J.
\newblock The creation and capture of rents: Wages and innovation in a panel of
  {U.K.} companies.
\newblock \emph{Quarterly Journal of Economics}, 111\penalty0 (1):\penalty0
  195--226, 1996.

\bibitem[Wang and Young(2026)]{WangYoung2026}
Wang, S. and Young, S.
\newblock The distributional effects of firm demand changes: Evidence from
  {U.S.} worker-owner data.
\newblock Working paper, March 12 revision, 2026.

\end{thebibliography}

\begin{thebibliography}{36}
\providecommand{\natexlab}[1]{#1}
\providecommand{\url}[1]{\texttt{#1}}
\expandafter\ifx\csname urlstyle\endcsname\relax
  \providecommand{\doi}[1]{doi: #1}\else
  \providecommand{\doi}{doi: \begingroup \urlstyle{rm}\Url}\fi

\bibitem[Abowd and Lemieux(1993)]{AbowdLemieux1993}
Abowd, J.~M. and Lemieux, T.
\newblock The effects of product market competition on collective bargaining
  agreements: The case of foreign competition in {C}anada.
\newblock \emph{Quarterly Journal of Economics}, 108\penalty0 (4):\penalty0
  983--1014, 1993.

\bibitem[Acemoglu et~al.(2025)Acemoglu, He, and
  le~Maire]{AcemogluHeLeMaire2025}
Acemoglu, D., He, A.~X., and le~Maire, D.
\newblock Eclipse of rent-sharing: The effects of managers' business education
  on wages and the labor share in the {US} and {Denmark}.
\newblock \emph{American Economic Review}, 2025.
\newblock Forthcoming; manuscript dated June 2025.

\bibitem[Arai and Heyman(2009)]{AraiHeyman2009}
Arai, M. and Heyman, F.
\newblock Microdata evidence on rent-sharing.
\newblock \emph{Applied Economics}, 41\penalty0 (23):\penalty0 2965--2976,
  2009.

\bibitem[Barth et~al.(2016)Barth, Bryson, Davis, and Freeman]{BarthEtAl2016}
Barth, E., Bryson, A., Davis, J.~C., and Freeman, R.
\newblock It's where you work: Increases in the dispersion of earnings across
  establishments and individuals in the {United States}.
\newblock \emph{Journal of Labor Economics}, 34\penalty0 (S2):\penalty0
  S67--S97, 2016.

\bibitem[Bassier and Budlender(2026)]{BassierBudlender2026}
Bassier, I. and Budlender, J.
\newblock When do employers share? {Rent} sharing, monopsony and minimum wages.
\newblock Working paper, April 29 revision, 2026.

\bibitem[Bastos et~al.(2026)Bastos, Monteiro, and
  Straume]{BastosMonteiroStraume2026}
Bastos, P., Monteiro, N.~P., and Straume, O.~R.
\newblock The division of revenues from unexpected demand shocks.
\newblock \emph{Scandinavian Journal of Economics}, 128\penalty0 (1):\penalty0
  33--72, 2026.

\bibitem[Bell et~al.(2022)Bell, Bloom, and Blundell]{BellBloomBlundell2022}
Bell, B., Bloom, N., and Blundell, J.
\newblock Income dynamics in the {United Kingdom} and the impact of the
  {Covid-19} recession.
\newblock \emph{Quantitative Economics}, 13\penalty0 (4):\penalty0 1849--1878,
  2022.

\bibitem[Bell et~al.(2024)Bell, Bukowski, and Machin]{BellBukowskiMachin2024}
Bell, B., Bukowski, P., and Machin, S.
\newblock The decline in rent sharing.
\newblock \emph{Journal of Labor Economics}, 42\penalty0 (3):\penalty0
  683--716, 2024.

\bibitem[Bhuller et~al.(2026{\natexlab{a}})Bhuller, Delgado-Prieto, Hermo, and
  Lorentzen]{BhullerEtAl2026}
Bhuller, M., Delgado-Prieto, L., Hermo, S., and Lorentzen, L.
\newblock Wage-setting constraints and firm responses to demand shocks.
\newblock Working paper, November 9 revision, 2026{\natexlab{a}}.

\bibitem[Bhuller et~al.(2026{\natexlab{b}})Bhuller, Delgado-Prieto, and
  {\v{S}}koda]{BhullerDelgadoPrietoSkoda2026}
Bhuller, M., Delgado-Prieto, L., and {\v{S}}koda, S.
\newblock Perks under pressure? {Demand} shocks and firm provision of workplace
  amenities.
\newblock Working paper, November 2026 version, November 2026{\natexlab{b}}.

\bibitem[B{\"o}hm et~al.(2023)B{\"o}hm, Metzger, and
  Str{\"o}mberg]{BohmMetzgerStromberg2023}
B{\"o}hm, M.~J., Metzger, D., and Str{\"o}mberg, P.
\newblock {``Since You're So Rich, You Must Be Really Smart''}: Talent, rent
  sharing, and the finance wage premium.
\newblock \emph{Review of Economic Studies}, 90\penalty0 (5):\penalty0
  2215--2260, 2023.

\bibitem[Card et~al.(2014)Card, Devicienti, and Maida]{CardDevicientiMaida2014}
Card, D., Devicienti, F., and Maida, A.
\newblock Rent-sharing, holdup, and wages: Evidence from matched panel data.
\newblock \emph{Review of Economic Studies}, 81\penalty0 (1):\penalty0 84--111,
  2014.

\bibitem[Card et~al.(2018)Card, Cardoso, Heining, and Kline]{CCHK2018}
Card, D., Cardoso, A.~R., Heining, J., and Kline, P.
\newblock Firms and labor market inequality: Evidence and some theory.
\newblock \emph{Journal of Labor Economics}, 36\penalty0 (S1):\penalty0
  S13--S70, 2018.

\bibitem[Carvalho et~al.(2024)Carvalho, Galindo~da Fonseca, and
  Santarrosa]{CarvalhoEtAl2024}
Carvalho, M., Galindo~da Fonseca, J., and Santarrosa, R.
\newblock How are wages determined? {A} quasi-experimental test of wage
  determination theories.
\newblock Working paper, March 12 revision, 2024.

\bibitem[Dhyne et~al.(2025)Dhyne, Kikkawa, Komatsu, Mogstad, and
  Tintelnot]{DhyneEtAl2025}
Dhyne, E., Kikkawa, A.~K., Komatsu, T., Mogstad, M., and Tintelnot, F.
\newblock Firm responses and wage effects of foreign demand shocks with fixed
  labor costs and monopsony.
\newblock \emph{American Economic Review}, 115\penalty0 (12):\penalty0
  4328--4368, December 2025.

\bibitem[Du~Caju et~al.(2011)Du~Caju, Rycx, and Tojerow]{DuCajuRycxTojerow2011}
Du~Caju, P., Rycx, F., and Tojerow, I.
\newblock Inter-industry wage differentials: How much does rent sharing matter?
\newblock \emph{The Manchester School}, 79\penalty0 (4):\penalty0 691--717,
  2011.

\bibitem[Estev{\~a}o and Tevlin(2003)]{EstevaoTevlin2003}
Estev{\~a}o, M. and Tevlin, S.
\newblock Do firms share their success with workers? {The} response of wages to
  product market conditions.
\newblock \emph{Economica}, 70\penalty0 (280):\penalty0 597--617, 2003.

\bibitem[Fagereng et~al.(2018)Fagereng, Guiso, and
  Pistaferri]{FagerengGuisoPistaferri2018}
Fagereng, A., Guiso, L., and Pistaferri, L.
\newblock Portfolio choices, firm shocks, and uninsurable wage risk.
\newblock \emph{Review of Economic Studies}, 85\penalty0 (1):\penalty0
  437--474, 2018.

\bibitem[Garin and Silv{\'e}rio(2024)]{GarinSilverio2024}
Garin, A. and Silv{\'e}rio, F.
\newblock How responsive are wages to firm-specific changes in labour demand?
  {Evidence} from idiosyncratic export demand shocks.
\newblock \emph{Review of Economic Studies}, 91\penalty0 (3):\penalty0
  1671--1710, 2024.

\bibitem[Guiso et~al.(2005)Guiso, Pistaferri, and
  Schivardi]{GuisoPistaferriSchivardi2005}
Guiso, L., Pistaferri, L., and Schivardi, F.
\newblock Insurance within the firm.
\newblock \emph{Journal of Political Economy}, 113\penalty0 (5):\penalty0
  1054--1087, 2005.

\bibitem[G{\"u}rtzgen(2009)]{Guertzgen2009}
G{\"u}rtzgen, N.
\newblock Rent-sharing and collective bargaining coverage: Evidence from linked
  employer--employee data.
\newblock \emph{Scandinavian Journal of Economics}, 111\penalty0 (2):\penalty0
  323--349, 2009.

\bibitem[Hermo(2025)]{Hermo2025}
Hermo, S.
\newblock Collective bargaining networks and the propagation of shocks.
\newblock Discussion Paper 157/25, RFBerlin, December 2025.

\bibitem[Hildreth(1998)]{Hildreth1998}
Hildreth, A. K.~G.
\newblock Rent-sharing and wages: Product demand or technology driven premia?
\newblock \emph{Economics of Innovation and New Technology}, 5\penalty0
  (2--4):\penalty0 199--226, 1998.

\bibitem[Hildreth and Oswald(1997)]{HildrethOswald1997}
Hildreth, A. K.~G. and Oswald, A.~J.
\newblock Rent-sharing and wages: Evidence from company and establishment
  panels.
\newblock \emph{Journal of Labor Economics}, 15\penalty0 (2):\penalty0
  318--337, 1997.

\bibitem[Kline et~al.(2019)Kline, Petkova, Williams, and
  Zidar]{kline2019patents}
Kline, P., Petkova, N., Williams, H., and Zidar, O.
\newblock Who profits from patents? {Rent}-sharing at innovative firms.
\newblock \emph{Quarterly Journal of Economics}, 134\penalty0 (3):\penalty0
  1343--1404, August 2019.

\bibitem[Kroft et~al.(2025)Kroft, Luo, Mogstad, and Setzler]{KroftEtAl2025}
Kroft, K., Luo, Y., Mogstad, M., and Setzler, B.
\newblock Imperfect competition and rents in labor and product markets: The
  case of the construction industry.
\newblock \emph{American Economic Review}, 115\penalty0 (9):\penalty0
  2926--2969, September 2025.

\bibitem[Lamadon et~al.(2022)Lamadon, Mogstad, and Setzler]{LMS2022}
Lamadon, T., Mogstad, M., and Setzler, B.
\newblock Imperfect competition, compensating differentials, and rent sharing
  in the {US} labor market.
\newblock \emph{American Economic Review}, 112\penalty0 (1):\penalty0 169--212,
  2022.

\bibitem[Maibom and Vejlin(2026)]{MaibomVejlin2026}
Maibom, J. and Vejlin, R.
\newblock Passthrough of firm performance to income and employment status.
\newblock \emph{Journal of Political Economy Microeconomics}, 2026.
\newblock Forthcoming; accepted manuscript dated September 9, 2026.

\bibitem[Margolis and Salvanes(2001)]{MargolisSalvanes2001}
Margolis, D.~N. and Salvanes, K.~G.
\newblock Do firms really share rents with their workers?
\newblock IZA Discussion Paper 330, Institute for the Study of Labor (IZA),
  July 2001.

\bibitem[Martins(2009)]{Martins2009}
Martins, P.~S.
\newblock Rent sharing before and after the wage bill.
\newblock \emph{Applied Economics}, 41\penalty0 (17):\penalty0 2133--2151,
  2009.

\bibitem[McDonald and Solow(1981)]{McDonaldSolow1981}
McDonald, I.~M. and Solow, R.~M.
\newblock Wage bargaining and employment.
\newblock \emph{American Economic Review}, 71\penalty0 (5):\penalty0 896--908,
  1981.

\bibitem[Mertens et~al.(2026)Mertens, Mueller, and
  Neuschaeffer]{MertensEtAl2026}
Mertens, M., Mueller, S., and Neuschaeffer, G.
\newblock Identifying rent-sharing using firms' energy input mix.
\newblock \emph{Journal of the European Economic Association}, 2026.
\newblock Advance online publication, jvag006.

\bibitem[Nickell and Andrews(1983)]{NickellAndrews1983}
Nickell, S. and Andrews, M.
\newblock Unions, real wages and employment in {Britain} 1951-79.
\newblock \emph{Oxford Economic Papers}, 35:\penalty0 183--206, 1983.

\bibitem[Seegmiller(2023)]{Seegmiller2023}
Seegmiller, B.
\newblock Valuing labor market power: The role of productivity advantages.
\newblock Working paper, December revision, 2023.

\bibitem[Van~Reenen(1996)]{VanReenen1996}
Van~Reenen, J.
\newblock The creation and capture of rents: Wages and innovation in a panel of
  {U.K.} companies.
\newblock \emph{Quarterly Journal of Economics}, 111\penalty0 (1):\penalty0
  195--226, 1996.

\bibitem[Wang and Young(2026)]{WangYoung2026}
Wang, S. and Young, S.
\newblock The distributional effects of firm demand changes: Evidence from
  {U.S.} worker-owner data.
\newblock Working paper, March 12 revision, 2026.

\end{thebibliography}
\end{document}